\documentclass[
 reprint,
 amsmath,
 amssymb,
 aps,
 superscriptaddress,
 floatfix,
]{revtex4-2}

\usepackage{graphicx}
\usepackage{dcolumn}
\usepackage{bm}
\usepackage{xfrac}
\usepackage{nicefrac}
\usepackage[
	colorlinks=true, 
	linkcolor=blue, 
	citecolor=blue, 
	urlcolor=blue
	]{hyperref}
\usepackage{booktabs, tabularx, longtable, array}
\makeatletter
\@ifpackagelater{array}{2025/01/01}{\let\switch@array\relax}{}
\makeatother

\usepackage{bibunits}
\usepackage{color}
\usepackage{colortbl}
\usepackage{mathtools}
\usepackage{amsthm}
\usepackage{dsfont}
\usepackage{mathrsfs}
\usepackage{multirow}
\usepackage[version=4]{mhchem}
\usepackage[section]{placeins}
\usepackage{microtype}

\makeatletter
\newcommand{\inh}{\mathrel{\mathpalette\inh@\relax}}
\newcommand{\inh@}[2]{\scalebox{1.35}[1]{$\m@th#1\dashv$}}
\makeatother
\usepackage[T1]{fontenc}

\begin{document}
\begin{bibunit}[apsrev4-2]

\title{
Higher-order interactions enable emergent coexistence in microbial communities
}
\author{Yiyuan Niu}
\affiliation{School of Physics, Sun Yat-sen University, Guangzhou 510275, China}

\author{Ju Kang}
\affiliation{School of Ecology, Sun Yat-sen University, Shenzhen 518107, China}
\affiliation{Department of Mathematics and Physics, School of Artificial Intelligence in Medicine, Guilin Medical University, Guilin 541199, China}

\author{Xin Wang}
\email{wangxin36@mail.sysu.edu.cn}
\affiliation{School of Physics, Sun Yat-sen University, Guangzhou 510275, China}

\begin{abstract}
Understanding how microbial biodiversity is maintained is a fundamental challenge in ecology. Although species that exclude one another in pairwise competition can nevertheless persist in multispecies communities, the mechanisms underlying such emergent coexistence remain poorly understood. Here, we show that detoxification-mediated higher-order interactions (HOIs) can sustain multispecies coexistence even when all pairwise competitions result in competitive exclusion. 
In our model, a third consumer degrades inhibitory toxins, fundamentally reshaping competitive interactions within a strictly transitive hierarchy. Strong HOIs give rise to stable coexistence through a saddle-node bifurcation and further promote persistent population oscillations through a Hopf bifurcation. Our model quantitatively illustrates the rank-abundance curves observed in terrestrial and marine microbial communities. These findings reveal how HOIs facilitate biodiversity beyond the constraints imposed by pairwise competition and provide a mechanistic explanation for the emergence and maintenance of biodiversity in complex microbial communities.
\end{abstract}


\maketitle

\textit{Introduction.---} Microbial communities exhibit extensive taxonomic diversity, with composition varying substantially across habitats~\cite{2006_PNAS_Fierer,2015_Science_Sunagawa,2017_Nature_Thompson}. 
How this diversity is maintained remains a fundamental question in ecology~\cite{2007_NatRevMicrobiol_Prosser,2005_Science_Pennisi,1961_AmNat_Hutchinson_Plankton}. 
Emergent coexistence can arise in multispecies microbial communities even when species pairs are competitively excluded~\cite{2023_Science_Sanchez}. 
Yet pairwise competition outcomes often predict multispecies community assembly~\cite{2017_NE_Friedman_JGore,2023_PNAS_Lee}, raising the question of how species with transitive competitive hierarchies can nevertheless coexist in multispecies communities.

In microbial communities, environmental conditions can shape metabolic strategies~\cite{2014_PLoSBiol_New}, 
thereby influencing species interactions and coexistence~\cite{2019_EnvironmentalFluctuations2Species,2014_CellRep_Segre}.
When growing on mixed carbon sources, microbes adjust protein allocation to optimize growth~\cite{2019_NatCommun_Wang}. 
Such allocation constraints can generate metabolic trade-offs that promote species coexistence~\cite{2017_PRL_PosfaiWingreen}, while also shaping substrate utilization and giving rise to overflow metabolism~\cite{2025_eLife_WangOverflow}.
The costless secretion of overflow metabolites can make additional substrates available to other species~\cite{2019_NatComm_Segre, 2019_PLoSBiol_SanchezGorostiaga}, 
facilitating coexistence~\cite{2016_PLoSBiol_HoekGore}, 
while also influencing community assembly and coalescence~\cite{2018_Science_Goldford,2022_Sanchez_Cohesiveness}.
Beyond these metabolism-mediated mechanisms, coexistence can be promoted by intraspecific interference through negative feedback~\cite{2024_eLife_Kang}, whereas growth-motility trade-offs can promote bacterial coexistence by facilitating spatial segregation~\cite{2020_Nature_GudeTans}. 

At the community level, coexistence also depends on the overall structure of species interactions~\cite{2012_Science_Kondoh,2015_Science_KFoster}. 
Rock--paper--scissors dynamics can promote coexistence~\cite{2002_Nature_Kerr,2006_Schamp,2017_Gallien}, although their prevalence varies across taxa and communities~\cite{2017_Godoy,2018_JEcol_Soliveres,2023_ISMEJ_Verdu}. Recent theoretical work has further shown that indirect effects can generate emergent coexistence under transitive competition~\cite{2025_EcolLett_MillerMax,2026_PLOSCB_AguadeGorgorioKefi}. 
However, existing models of transitive competition still allow certain species pairs to coexist.
How can multispecies coexistence emerge despite universal pairwise exclusion under a strictly transitive hierarchy?

Higher-order interactions (HOIs), in which a third species modifies the interaction between two others~\cite{1993_AmNat_Wootton}, provide a potential mechanism for overcoming pairwise exclusion. 
By making interactions dependent on community composition~\cite{2017_Nature_Allesina}, 
HOIs can generate community dynamics beyond pairwise models~\cite{2016_NC_Kishony,2019_Letten_Stouffer}. 
Secreted metabolites can reshape the chemical environment~\cite{2012_MicrobCellFact_Paczia,2022_NatMicrobiol_Yu,2019_NatComm_Niehaus}, enabling microbes to degrade or inactivate inhibitory compounds and thereby alleviate pairwise inhibition~\cite{2015_Nature_Kelsic,2016_PLoSBiol_Sorg,2023_NatComm_Semenec}. 
However, the stability of HOI-mediated coexistence depends on the interplay between pairwise and HOI structures~\cite{2024_EcolLett_Gibbs}. 
Whether such detoxification-mediated HOIs can sustain stable coexistence when all species pairs exhibit exclusion remains unknown.

Here, we show that detoxification-mediated HOIs can sustain emergent coexistence in a consumer--resource model with $S_C$ consumers and $S_R$ resources. 
Building on the metabolic trade-off framework~\cite{2017_PRL_PosfaiWingreen}, we incorporate heterogeneous maximal growth rates $\mu_i^{\max}$ across species, while neglecting complex growth responses to resource mixtures~\cite{2019_NatCommun_Wang,2025_eLife_WangOverflow}. 
We impose a strictly transitive hierarchy of pairwise exclusion mediated by toxin inhibition. 
Above a critical HOI strength, a saddle-node bifurcation gives rise to a coexistence region in which the exclusion state remains stable. Along the coexistence branch, a Hopf bifurcation can further destabilize the equilibrium and generate persistent oscillations driven by the saturation of detoxification at high resource supply.

To assess the empirical relevance of this mechanism, we compare model predictions with reported relative-abundance profiles from two \textit{in vitro} microbial communities with known exclusion hierarchies~\cite{2023_Science_Sanchez}. The model also illustrates the S-shaped rank-abundance curves observed in terrestrial and marine microbial communities~\cite{2022_Science_HuGore,2008_PNAS_Fuhrman}. 
Finally, using a static cavity closure, we derive an explicit equilibrium abundance distribution for species-rich communities~\cite{2008_PNAS_Fuhrman,2018_NatEcolEvol_SerGiacomi}. 
Together, our results establish detoxification-mediated HOIs as a mechanism for sustaining multispecies coexistence despite universal pairwise exclusion, even under a strictly transitive exclusion hierarchy.

\begin{figure}[t]
    \includegraphics[width=\columnwidth]{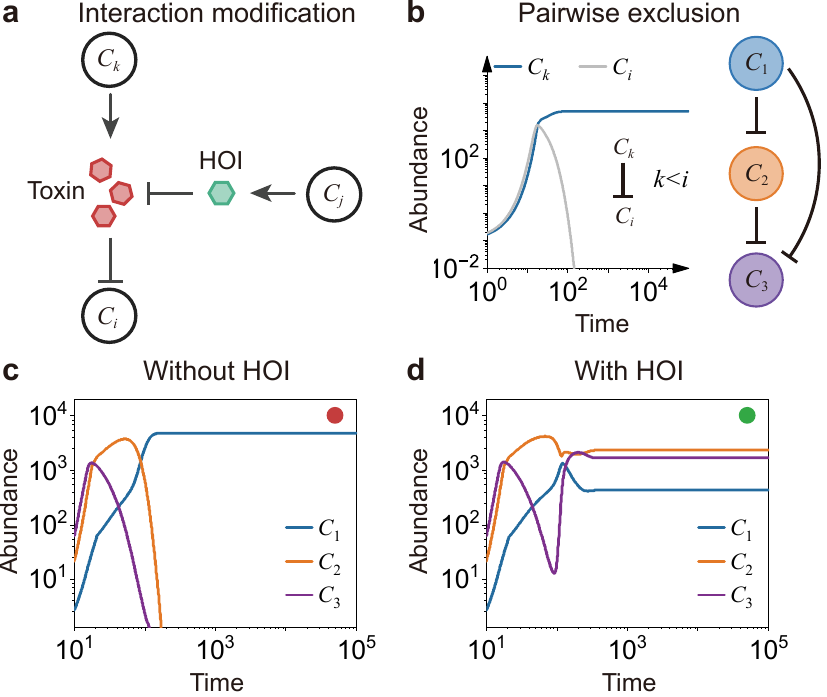}
    \caption{
        Detoxification-mediated higher-order interactions (HOIs) enable coexistence despite pairwise exclusion. (a) Consumer $C_j$ produces enzyme $E_{kij}$, which degrades toxin $T_{ki}$ produced by $C_k$, thereby protecting $C_i$. (b) The pairwise exclusion hierarchy is $C_1\inh C_2\inh C_3$, where $\inh$ denotes inhibition and each species excludes those below it. A representative time series of pairwise exclusion is shown. (c) Without HOIs, only $C_1$ persists. (d) With HOIs, all three species coexist at a stable equilibrium. Panels (c) and (d) use the same community and parameters except for the HOI strength $\gamma$ and maximal detoxification capacity $V^{\mathrm{max}}$. The red dot in (c) and the green dot in (d) correspond to the red and solid-green dots in Fig.~\ref{fig:coexistence-threshold}(a), respectively.
    }
    \label{fig:interaction-modification}
\end{figure}

\textit{Model.---}
We consider $S_C$ consumer species $C_i$ competing for $S_R$ abiotic resources $R_\alpha$. Under an exclusion hierarchy $C_1\inh C_2\inh\cdots\inh C_{S_C}$, where $\inh$ denotes inhibition, higher-ranked consumers $C_k$ ($k<i$) inhibit lower-ranked consumers $C_i$ through toxin production ($T_{ki}$). A third-party consumer $C_j$, in turn, produces an enzyme $E_{kij}$ that degrades the toxin $T_{ki}$, thereby protecting $C_i$ from inhibition [Fig.~\ref{fig:interaction-modification}(a)]. This interaction modification gives rise to higher-order interactions (HOIs) within the exclusion hierarchy.
The resulting dynamics are
\begin{equation}\label{eq:system}
\begin{cases}
\dot{C}_i =
C_i\left[
\dfrac{g_i(\mathbf R)}{I_i\left(\mathbf{T}\right)}
-m_i-D
\right],\\[15pt]
\dot{R}_\alpha =
D\left(K_\alpha-R_\alpha\right)
-\sum_i \phi_{i\alpha}C_i\dfrac{f_{i\alpha}(R_\alpha)}{w_{i\alpha}},\\[15pt]
\dot{T}_{ki} =
\xi_T C_kg_k(\mathbf R)
-D\,T_{ki}-\sum_{j\neq k,i}E_{kij}\,h(T_{ki}),\\[15pt]
\dot{E}_{kij} =
\xi_E C_jg_j(\mathbf R)
-D\,E_{kij}.
\end{cases}
\end{equation}
To describe microbial growth on mixed resources, we adopt a microbial proteome-allocation framework~\cite{2019_NatCommun_Wang,2017_PRL_PosfaiWingreen}, and use the simplified metabolic trade-off model to describe the growth rate~\cite{2017_PRL_PosfaiWingreen}. Specifically, we allow species to differ in maximal growth rates $\mu_i^{\max}$ and loss rates $m_i$. 
The allocation fractions satisfy $\sum_\alpha \phi_{i\alpha}=1$, and the resulting growth rate is
\begin{equation}\label{eq:growth}
g_i(\mathbf R)=\sum_\alpha\phi_{i\alpha}f_{i\alpha}(R_\alpha)
\end{equation}
The resource-specific growth function $f_{i\alpha}$ follows Monod kinetics,
$f_{i\alpha}(R_\alpha)=\dfrac{\mu_i^{\max}R_\alpha}{K^M_{i\alpha}+R_\alpha}$,
where $K^M_{i\alpha}$ is the Monod constant~\cite{1949_AnnuRevMicrobiol_Monod}. 

Consumer inhibition is described by the factor $I_i=\prod_{k< i}\left(1+\dfrac{T_{ki}}{K^T_{ki}}\right)$, assuming independent toxin-target binding~\cite{2020_CRC_Alon}, where $K^T_{ki}$ is the corresponding half-inhibitory concentration. 
Toxin degradation by detoxifying enzymes follows Michaelis--Menten kinetics,
$h(T_{ki})=\dfrac{V^{\max}T_{ki}}{K^E+T_{ki}}$,
where $h(T_{ki})$ is the degradation rate, $V^{\max}$ is the maximal degradation rate per enzyme concentration, and $K^E$ is the Michaelis constant.

Here, $D$ is the dilution rate, $K_\alpha$ the resource supply concentration, \(w_{i\alpha}\) the biomass yield, and $\xi_T$ and $\xi_E$ the toxin and enzyme secretion yields, respectively. We neglect the metabolic costs of toxin and detoxifier production~\cite{2019_NatComm_Segre}.

\begin{figure}[t]
    \includegraphics[width=\columnwidth]{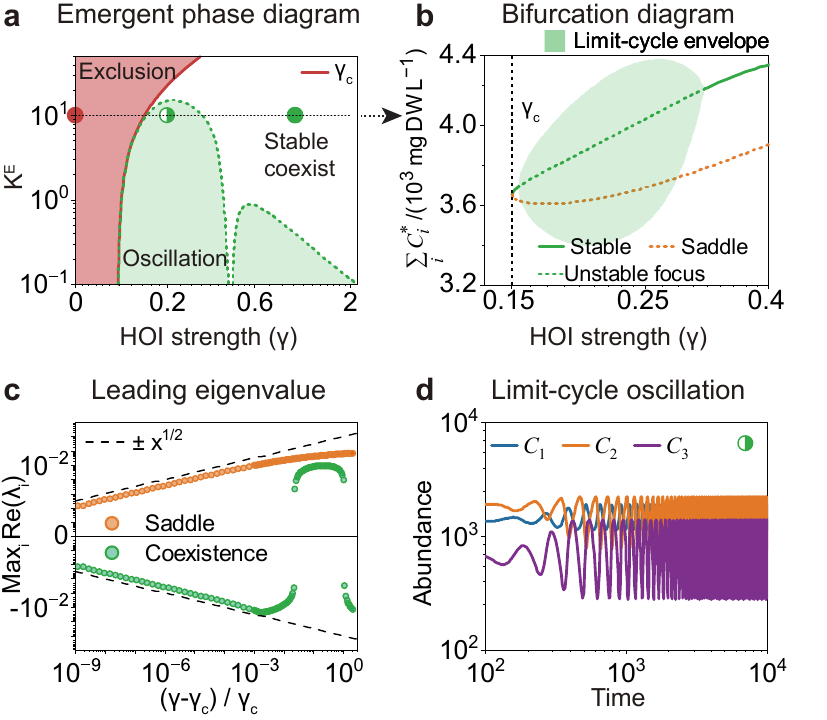}
    \caption{
        Emergent coexistence through saddle-node bifurcation and oscillatory coexistence. (a) Phase diagram in HOI strength $\gamma$ and Michaelis--Menten constant $K^{E}$. The solid curve denotes the coexistence threshold $\gamma_c$; above it, coexistence is stable (white) or oscillatory (green). Red, half-filled, and solid green dots indicate exclusion, oscillatory coexistence, and stable coexistence, respectively. The dotted line marks the parameters used in (b, c). 
        (b) Total consumer abundance $\sum_iC^\ast_i$ along the coexistence (green) and saddle  (orange) branches; shading indicates the limit-cycle envelope. 
        (c) Maximum real eigenvalue along the saddle (orange) and coexistence (green) branches, exhibiting square-root scaling near $\gamma_c$.
        The Hopf bifurcation occurs when the leading eigenvalues cross the imaginary axis. 
        (d) Consumer abundance time series illustrating limit-cycle oscillations (half-filled green dot in (a)).
    }
    \label{fig:coexistence-threshold}
\end{figure}

\textit{Pairwise exclusion.---}
We first consider a pair of consumers $C_k$ and $C_i$, where $k<i$ and $C_k$ is the higher-ranked consumer that inhibits $C_i$.
The point $(C_k^\ast,0)$ denotes the equilibrium in which $C_k$ persists under the monoculture. 
The effective toxin strength is $\tau_{ki}=\xi_T/(K^T_{ki}D)$. 
The exclusion equilibrium is locally stable against invasion by $C_i$ when $\tau_{ki}>\tau^c_{ki}$, where the critical strength is
\begin{equation}
\tau^{c}_{ki}=\frac{g_i^{\ast}/(m_i+D)-1}{C_k^{\ast}(m_k+D)},
\label{eq:exclusion-bound}
\end{equation}
where $g_i^\ast\equiv g_i(\mathbf R^\ast)$ and $\mathbf R^\ast$ is the resource equilibrium in the monoculture of $C_k$. When the zero-growth isoclines do not intersect, the exclusion equilibrium is globally stable. 
Applying this criterion to all pairs establishes a strict exclusion hierarchy in which each higher-ranked consumer excludes all lower-ranked consumers [Fig.~\ref{fig:interaction-modification}(b)].

\textit{HOI-induced emergent coexistence.---}
We next examine how HOIs reshape the equilibrium structure and enable species coexistence. In the absence of detoxification, competitive exclusion prevails, with only the top-ranked consumer $C_1$ persisting [Fig.~\ref{fig:interaction-modification}(c)]. As the HOI strength $\gamma=V^{\max}\xi_E/D$ increases, a coexistence equilibrium emerges above a critical threshold $\gamma_c$.

Analysis of the Jacobian $\mathbf J$ along the equilibrium branches reveals a saddle-node bifurcation at $\gamma_c$, where a stable coexistence equilibrium and an unstable saddle emerge simultaneously at $\det(\mathbf J)=0$ [Fig.~\ref{fig:coexistence-threshold}(a,b)]. Near the bifurcation point, the leading eigenvalue exhibits the characteristic square-root scaling
\begin{equation}
\lambda_{\text{max}}
\simeq
\pm 2\sqrt{-c\nu(\gamma-\gamma_c)}.
\label{eq:bifurcation}
\end{equation}
Here, $c$ and $\nu$ are the normal-form coefficients (Sec.~\ref{sec:gamma-sn}). The opposite signs correspond to the coexistence and saddle branches, respectively, as illustrated in Fig.~\ref{fig:coexistence-threshold}(c). Importantly, the original exclusion equilibrium remains stable beyond $\gamma_c$. Thus, the emergent coexistence does not immediately eliminate competitive exclusion, but instead creates a bistable regime in which the long-term community state depends on initial conditions.

The coexistence branch can undergo a further transition through a Hopf bifurcation, at which a complex-conjugate pair of eigenvalues crosses the imaginary axis, satisfying $\det(i\omega\mathbf 1-\mathbf J)=0$ for $\omega>0$. 
This instability gives rise to a stable limit cycle, leading to sustained oscillations in consumer abundances [Fig.~\ref{fig:coexistence-threshold}(d)]. Notably, oscillatory coexistence appears in the low-$K^E$ regime, suggesting that the saturation of detoxification capacity plays an important role in destabilizing steady coexistence and promoting persistent oscillations.

\textit{Local effective representation of classical HOIs.---}
To connect these dynamics to classical HOI models, we eliminate variables $\mathbf{R}$, $\mathbf{T}$, and $\mathbf{E}$ at steady state, and expand the effective per-capita growth rates $\dot C_i/C_i$ to second order around the empty community. This gives 
\begin{equation}\label{eq:effective-hoi}
\dot C_k\simeq C_k\left(
\kappa_k-\sum_i B_{ki}C_i
+\sum_{i\neq k}\sum_{j\neq i,k}H_{kij}C_iC_j
\right),    
\end{equation}
where $\kappa_k$ is the intrinsic growth rate, $B_{ki}$ the pairwise interaction coefficient, and $H_{kij}$ an ordered HOI coefficient; $g_i^0\equiv g_i(\mathbf K)$ is the growth rate in the empty community. 
The change in the HOI coefficients under detoxification, $\Delta H_{kij}$, is 
\begin{equation}
\begin{aligned}
\Delta H_{kij}
=\frac{\gamma}{2K^E}\frac{g_i^0g_j^0g_k^0}{D}
(\tau_{ik}+\tau_{jk})>0.
\end{aligned}
\label{eq:h-gamma}
\end{equation}
Detoxifying-enzyme production can therefore modify toxin-mediated inhibition and generate an increment in the effective HOI coefficient.

\begin{figure}[t]
    \includegraphics[width=\columnwidth]{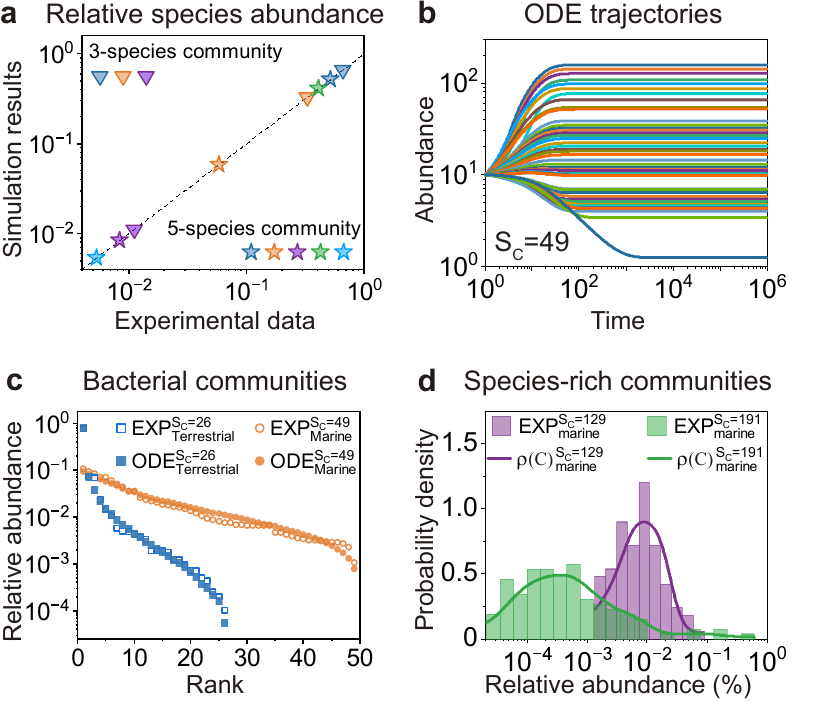}
\caption{ Community dynamics and abundance distributions in model and microbial communities. (a) Simulation versus measured relative abundances in two \textit{in vitro} communities containing three and five species~\cite{2023_Science_Sanchez}, with the observed exclusion hierarchy imposed. The dashed line denotes the identity line. Both communities exhibit close correspondence, with Pearson correlations of $r>0.999$ and rRMSEs of $0.64\%$ and $1.7\times10^{-5}\%$, both below the $10\%$ threshold.
    (b) Abundance trajectories for a marine community with $S_C=49$ consumers. 
    (c) Rank-abundance curves for the terrestrial and marine bacterial communities, comparing empirical distributions (open symbols) with ODE simulations (filled symbols)~\cite{2022_Science_HuGore,2008_PNAS_Fuhrman}; Kolmogorov--Smirnov (KS) tests on relative-abundance samples give $p^{S_C=26}_\text{Terrestrial}=0.501$ and $p^{S_C=49}_\text{Marine}=0.705$, respectively (with a significance threshold of 0.05). 
(d) Relative-abundance distributions for the two marine communities~\cite{2008_PNAS_Fuhrman,2018_NatEcolEvol_SerGiacomi}; bars show observed distributions and curves show the static-cavity results, $\rho(C)$. KS tests of the full distributions give $p^{S_C=129}_\text{Marine}=0.904$ and $p^{S_C=191}_\text{Marine}=0.951$ for the two marine microbial communities, respectively.}
\label{fig:community-abundance}
\end{figure}

\textit{Empirical abundance patterns across community sizes.---}
We next examine whether the mechanisms identified above can account for empirical abundance patterns, from small assembled communities to species-rich natural microbial communities. 
For the three- and five-species \textit{in vitro} communities, 
we constrain the model parameters using the measured species abundances from experiments~\cite{2023_Science_Sanchez}, while imposing the experimentally observed exclusion hierarchy [Fig.~\ref{fig:community-abundance}(a)]. 
To assess whether the model captures abundance patterns beyond individual communities,
we account for interspecific variation in $m$, incorporating a coefficient of variation (CV) of approximately 0.3, consistent with empirical estimates~\cite{2024_eLife_Kang,2003_Menon}.
We further examine the S-shaped rank-abundance curves observed in terrestrial and marine bacterial communities~\cite{2022_Science_HuGore,2008_PNAS_Fuhrman}, and compare them with the simulated community dynamics [Fig.~\ref{fig:community-abundance}(b, c)]. 

For species-rich communities, we extend the analysis using a static-cavity closure of dynamical mean-field theory (DMFT)~\cite{2017_PRE_Bunin,2017_PRL_TikhonovMonasson,2023_PRL_RosBiroliBunin}, which allows us to derive the statistical distribution of equilibrium species abundances~\cite{2008_PNAS_Fuhrman,2018_NatEcolEvol_SerGiacomi}. Within this framework, the equilibrium abundance of species $i$ is given by
\begin{equation}
    C^\ast_i=
    \max\left\{
        \frac{b_i-(m_i+D)\,I_i}{\lambda_i}, 0
    \right\}
    \label{eq:dmft-abundance}
\end{equation}
where $\lambda_i=-\partial g_i/\partial C_i$ is evaluated at the quasi-steady resource concentrations ($\dot{\mathbf R}=0$), $b_i=g_i+\lambda_iC_i$ is the cavity growth field, and $I_i$ is the inhibition factor. 

Defining $L_i\equiv\ln I_i$, species $i$ survives when the inhibition falls below $L_i^c$, with survival probability $s_i=\Pr(L_i<L_i^c)$. Assuming that $L_i$ follows a Gaussian distribution, $L_i\sim\mathcal N(\bar L_i,\sigma_{L_i}^2)$, we obtain the theoretical distribution of equilibrium abundances:
\begin{equation}
\rho_i(C)
=
\frac{1}{s_i\sqrt{2\pi}\sigma_{L_i}}
\exp\!\left[-\frac{(L_i(C)-\bar L_i)^2}{2\sigma_{L_i}^2}\right]
\frac{\lambda_i}{b_i-\lambda_iC}.
\label{eq:conditional-density}
\end{equation}
where $0<C<b_i/\lambda_i$.
Finally, we compare the theoretical abundance distributions $\rho_i(C)$ with empirical species-level abundance distributions from marine microbial communities~\cite{2008_PNAS_Fuhrman,2018_NatEcolEvol_SerGiacomi}, using Kolmogorov--Smirnov (KS) tests to quantify their agreement [Fig.~\ref{fig:community-abundance}(d)].

\textit{Summary and discussion.---} 
Emergent coexistence poses a puzzle for understanding microbial diversity: pairwise competition often predicts community assembly~\cite{2017_NE_Friedman_JGore}, yet multispecies coexistence can emerge despite strongly transitive exclusion hierarchies~\cite{2023_Science_Sanchez}.
Existing theories of hierarchical competition can explain such emergent coexistence, but require at least some species pairs to coexist, leaving open whether coexistence is possible under complete pairwise exclusion~\cite{2025_EcolLett_MillerMax,2026_PLOSCB_AguadeGorgorioKefi}. 
We address this question with a mechanistic model of HOIs in which toxin-mediated inhibition follows an exclusion hierarchy, while third-party consumers produce detoxifying enzymes that alleviate this inhibition.
We show that detoxification-mediated HOIs enable emergent coexistence through a saddle-node bifurcation while the exclusion equilibrium remains locally stable, with a Hopf bifurcation further giving rise to oscillatory coexistence. The model can accommodate constrained fits to three- and five-species \textit{in vitro} communities~\cite{2023_Science_Sanchez}, yields descriptive S-shaped rank-abundance profiles for terrestrial and marine bacterial communities~\cite{2022_Science_HuGore,2008_PNAS_Fuhrman}, and extends to species-rich marine communities through a static-cavity closure~\cite{2017_PRE_Bunin,2017_PRL_TikhonovMonasson,2023_PRL_RosBiroliBunin}.

HOIs can promote coexistence by modifying competitive interactions: 
third-party species can reverse pairwise competitive outcomes, thereby promoting coexistence in competitive networks~\cite{2017_Nature_Grilli,2026_EcolLett_Vandermeer}, whereas antibiotic production--degradation coupling can stabilize a cyclic microbial community~\cite{2015_Nature_Kelsic}.
Experimental studies further demonstrate biochemical cross-protection through distinct mechanisms, including intracellular antibiotic deactivation in a two-strain community~\cite{2016_PLoSBiol_Sorg} and extracellular enzymatic antibiotic degradation that protects a competing strain~\cite{2023_NatComm_Semenec}.
Yet it remains unclear whether detoxification-mediated HOIs can generate coexistence under a strictly transitive hierarchy in which all isolated pairwise communities are exclusionary. 
Our reduction reveals an additional positive detoxification-dependent contribution to the effective HOI coefficients, beyond the apparent HOIs generated by nonlinear consumer--resource dynamics~\cite{2019_Letten_Stouffer}. 
Mechanistically, this contribution allows a third species to attenuate toxin-mediated inhibition of a lower-ranked competitor, enabling coexistence without altering the underlying competitive hierarchy. Our results also illustrate that feasible coexistence need not imply stability, which depends on the interplay between pairwise interactions and HOIs~\cite{2024_EcolLett_Gibbs}. 
In our model, a saddle-node bifurcation generates a coexistence equilibrium while the exclusion equilibrium remains locally attracting, and a Hopf bifurcation can give rise to oscillatory coexistence.

The ecological relevance of detoxification-mediated coexistence depends on the conditions under which it occurs. Our model assumes a strictly transitive exclusion hierarchy, whereas natural communities may also exhibit intransitive relationships~\cite{2018_JEcol_Soliveres,2019_AmNat_Kinlock}, bistable exclusion~\cite{2016_NC_WrightVetsigian,2018_NatEcolEvol_KeLetten}, and coexistence between some species pairs~\cite{2023_Science_Sanchez}. Whether detoxification-mediated HOIs can promote coexistence across these alternative structures, including sparser or more heterogeneous exclusion networks, remains to be investigated. Moreover, third-party detoxification is constrained by substrate specificity, as toxins must be degradable by enzymes produced by other species. We have also not systematically examined how the connectance of toxin-mediated and higher-order interactions varies with community size. Our model further neglects the metabolic costs of toxin and detoxifying-enzyme production, which could alter coexistence boundaries~\cite{2016_PLoSBiol_Sorg,2017_JTheorBiol_Szilagyi} and potentially favor non-producing cheaters~\cite{2015_Nature_Kelsic,2013_MolSystBiol_Yurtsev,2016_NatMicrobiol_Gerardin}. Finally, other mechanisms, including cross-feeding and intraspecific interference, may also contribute to coexistence, and their relative importance compared with detoxification-mediated interactions remains unexplored~\cite{2018_Science_Goldford,2024_eLife_Kang}.

Our results identify detoxification-mediated HOIs as a biochemical mechanism through which coexistence can emerge at the community level, despite competitive exclusion between species pairs in isolation. 
Whether this mechanism operates in species-rich natural microbial communities, where interaction networks are considerably more complex than the strongly transitive exclusion hierarchy assumed in our model, remains an important question for future research.

\indent\textit{Acknowledgments}---This work was supported by National Natural Science Foundation for Excellent Young Scholars of China (Grant No. T2522042), and in part by National Natural Science Foundation of China (Grant No. 12474207).

\putbib[reference]
\end{bibunit}

\begin{bibunit}[apsrev4-2]
\clearpage
\onecolumngrid
\setcounter{section}{0}
\setcounter{equation}{0}
\setcounter{figure}{0}
\setcounter{table}{0}
\renewcommand{\thesection}{\Roman{section}}
\renewcommand{\thesubsection}{\Alph{subsection}}
\renewcommand{\thesubsubsection}{\arabic{subsubsection}}
\renewcommand{\theequation}{S\arabic{equation}}
\renewcommand{\thefigure}{S\arabic{figure}}
\renewcommand{\thetable}{S\arabic{table}}
\section*{Supplementary Material}
This Supplemental Material gives the derivations of the pairwise exclusion threshold (Sec.~\ref{sec:tauc}), the stability of the exclusion state and its independence of $V^{\mathrm{max}}$ and $K^{E}$ (Sec.~\ref{sec:exclusion-independence}), the coexistence bifurcations (Sec.~\ref{sec:gamma-sn}), the classical HOI reduction (Sec.~\ref{sec:effhoi}), and the equilibrium DMFT abundance law (Sec.~\ref{sec:dmft_sad}). Sections~\ref{sec:params}--\ref{sec:demo-params} collect notation, units, and parameters.

\section{Pairwise exclusion threshold}
\label{sec:tauc}\label{sec:tauc-derivation}
We consider a two-consumer subsystem in which $C_1$ excludes $C_2$, with no detoxifying consumer present. After relabeling, the same pairwise invasion criterion applies to any ordered resident--invader pair in the full community. The resource concentrations are $R_\alpha$ ($\alpha=1,\ldots,S_R$), and $T_{12}$ is the toxin produced by consumer 1 and acting on consumer 2. The subsystem dynamics are
\begin{equation}
	\begin{cases}
	\dot C_1=C_1\bigl[g_1(\mathbf R)-(m_1+D)\bigr],\\
	\dot C_2=C_2\bigl[g_2(\mathbf R)/(1+T_{12}/K^{T}_{12})-(m_2+D)\bigr],\\
	\dot R_\alpha=D(K_\alpha-R_\alpha)-\phi_{1\alpha}C_1 f_{1\alpha}/w_{1\alpha}
	-\phi_{2\alpha}C_2 f_{2\alpha}/w_{2\alpha},\\
	\dot T_{12}=\xi_T C_1g_1(\mathbf R)-D\,T_{12},
	\end{cases}
\label{eq:pair-exact}
\end{equation}
with $f_{j\alpha}(R_\alpha)=\mu^{\max}_j R_\alpha/(K^M+R_\alpha)$, $g_j(\mathbf R)=\sum_\alpha\phi_{j\alpha}f_{j\alpha}(R_\alpha)$, and all parameters positive. We define $\tau_{12}\equiv\xi_T/(K^{T}_{12}D)$, and let $\mathbf R^*$ be the resource vector at the invader-free equilibrium, with consumer coordinates $(C_1^*,0)$. At this equilibrium,
\begin{equation}
0=D(K_\alpha-R_\alpha^*)-\phi_{1\alpha}C_1^* f_{1\alpha}(R_\alpha^*)/w_{1\alpha},
\qquad
g_1(\mathbf R^*)=m_1+D.
\label{eq:monoculture}
\end{equation}
We denote the positive equilibrium solution by $(C_1^*,\mathbf R^*)$. Setting the toxin equation to zero at this equilibrium gives
\begin{equation}
T_{12}^*=\frac{\xi_T C_1^*g_1(\mathbf R^*)}{D}
=\frac{\xi_T C_1^*(m_1+D)}{D},
\qquad
\frac{T_{12}^*}{K^{T}_{12}}=\tau_{12}C_1^*(m_1+D).
\label{eq:toxin-resident}
\end{equation}
At $(C_2;C_1,\mathbf R,T_{12})=(0;C_1^*,\mathbf R^*,T_{12}^*)$, the invader equation is
\begin{equation}
\dot C_2=C_2\left[\frac{g_2(\mathbf R)}{1+T_{12}/K^{T}_{12}}-(m_2+D)\right].
\label{eq:invader-equation}
\end{equation}
Because its right-hand side is proportional to $C_2$, both the right-hand side and its derivatives with respect to the resident variables vanish at $C_2=0$. With variables ordered as $(C_2;C_1,\mathbf R,T_{12})$, the Jacobian is
\begin{equation}
\mathbf J(0,C_1^*,\mathbf R^*,T_{12}^*)=
\begin{pmatrix}
\lambda_{12} & \mathbf 0^{\top}\\
\ast & \mathbf J_{\rm res}
\end{pmatrix},
\qquad
\lambda_{12}=\frac{g_2(\mathbf R^*)}{1+T_{12}^*/K^{T}_{12}}-(m_2+D).
\label{eq:J-exclusion}
\end{equation}
Here $\ast$ denotes derivatives of the resident equations with respect to $C_2$, and $\mathbf J_{\rm res}$ is the resident block. Since $\mathbf J$ is block lower triangular,
\[
\det(\mu\mathbf I-\mathbf J)
=(\mu-\lambda_{12})\det(\mu\mathbf I-\mathbf J_{\rm res}),
\]
so $\lambda_{12}$ is an eigenvalue of the full Jacobian. By Eq.~\eqref{eq:toxin-resident},
\begin{equation}
\lambda_{12}=
\frac{g_2(\mathbf R^*)}{1+\tau_{12}C_1^*(m_1+D)}-(m_2+D).
\label{eq:lambda-exact}
\end{equation}
A real matrix is Hurwitz if all its eigenvalues have strictly negative real parts. The resource block is diagonal with strictly negative entries. The toxin variable does not feed back on the $C_1$ or resource equations, so $-D$ is an eigenvalue of $\mathbf J_{\rm res}$, and its remaining eigenvalues are those of the consumer--resource block. Differentiating the resident resource balance,
\begin{equation}
\frac{dR_\alpha^*}{dC_1}
=-\frac{\phi_{1\alpha}f_{1\alpha}(R_\alpha^*)/w_{1\alpha}}
{D+\phi_{1\alpha}C_1^* f'_{1\alpha}(R_\alpha^*)/w_{1\alpha}}<0,
\label{eq:dR-dC}
\end{equation}
and $\partial g_1/\partial R_\alpha=\phi_{1\alpha}f'_{1\alpha}(R_\alpha^*)\ge0$ gives
\begin{equation}
\frac{dg_1}{dC_1}\Big|_{C_2=0}
=\sum_\alpha\frac{\partial g_1}{\partial R_\alpha}
\frac{dR_\alpha^*}{dC_1}<0.
\label{eq:dg-dC}
\end{equation}
Because $\sum_\alpha\phi_{1\alpha}=1$ and $f'_{1\alpha}>0$, at least one term in this sum is strictly positive; the inequality is therefore strict. The characteristic-equation argument in Sec.~\ref{sec:exclusion-independence} (following Eq.~\eqref{eq:charpoly-excl}) establishes that the consumer--resource block is Hurwitz. Hence $\mathbf J_{\rm res}$ is Hurwitz, and $(C_1^*,0)$ is locally asymptotically stable if $\lambda_{12}<0$. This condition gives the invasion threshold:
\begin{equation}
\frac{g_2(\mathbf R^*)}{m_2+D}<1+\tau_{12}C_1^*(m_1+D).
\label{eq:lambda-ineq}
\end{equation}
If $g_2(\mathbf R^*)<m_2+D$, Eq.~\eqref{eq:lambda-ineq} holds for all $\tau_{12}\ge0$. If instead $g_2(\mathbf R^*)\ge m_2+D$, the condition is
\begin{equation}
\tau_{12}>\tau_{12}^{\rm inv}
\equiv
\frac{g_2(\mathbf R^*)/(m_2+D)-1}{C_1^*(m_1+D)}.
\label{eq:xcal-inv}
\end{equation}

Equation~\eqref{eq:xcal-inv} gives only the local stability condition. To examine whether the imposed pairwise exclusion is independent of the initial conditions, we further simplify the two-consumer subsystem by taking $K^M$, $w$, $K$, and $D$ to be species-independent while retaining the species differences in $\mu_j^{\max}$ and $m_j$, and by imposing the resource and toxin quasi-steady-state approximations:
\begin{equation}
D\left(K-R_\alpha\right)
=\frac{R_\alpha}{K^M+R_\alpha}\frac{1}{w}
\left(\phi_{1\alpha}\mu_1^{\max}C_1+\phi_{2\alpha}\mu_2^{\max}C_2\right).
\label{eq:resource-qss}
\end{equation}
Define
\begin{equation}
c_\alpha\equiv\frac{1}{wD}
\left(\phi_{1\alpha}\mu_1^{\max}C_1+\phi_{2\alpha}\mu_2^{\max}C_2\right).
\label{eq:c-alpha}
\end{equation}
Multiplying Eq.~\eqref{eq:resource-qss} by $(K^M+R_\alpha)$ gives
\begin{equation}
R_\alpha^2+(K^M-K+c_\alpha)R_\alpha-KK^M=0.
\label{eq:qss-quadratic}
\end{equation}
The two roots have opposite signs because their product is $-KK^M<0$. Hence the unique positive root is
\begin{equation}
R^{*}_{\alpha}=
\frac{K-K^{M}-c_\alpha
+\sqrt{(K-K^{M}-c_\alpha)^2+4K K^{M}}}{2}.
\label{eq:qss-root}
\end{equation}
The consumer zero-growth isoclines are
\begin{equation}
\left\{
\begin{aligned}
\mathcal{L}_1{:}\quad&\sum_\alpha\frac{\phi_{1\alpha}}{1+R^{*}_{\alpha}(c_\alpha)/K^{M}}
&&=1-\frac{m_1+D}{\mu^{\max}_1},\\
\mathcal{L}_2{:}\quad&\sum_\alpha\frac{\phi_{2\alpha}}{1+R^{*}_{\alpha}(c_\alpha)/K^{M}}
&&=1-\frac{m_2+D}{\mu^{\max}_2}\left[1+\tau C_1g_1(\mathbf R^{*})\right],
\end{aligned}
\right.
\label{eq:isocline}
\end{equation}
where $\tau\equiv\tau_{12}$ and $g_1=m_1+D$ on $\mathcal L_1$. Equation~\eqref{eq:resource-qss} determines $R_\alpha^*$ as a function of $C_1$ and $C_2$. As in Eq.~\eqref{eq:dR-dC}, $R_\alpha^*$ and hence each $g_j$ decreases with $C_1$ and $C_2$ because $\partial g_j/\partial R_\alpha\ge0$, with at least one strictly positive contribution since $\sum_\alpha\phi_{j\alpha}=1$ and $f'_{j\alpha}>0$. Therefore $\mathcal L_1$ is a decreasing curve $C_2(C_1)$:
\begin{equation}
\frac{dC_2}{dC_1}\Big|_{\mathcal L_1}
=-\frac{\partial g_1/\partial C_1}{\partial g_1/\partial C_2}<0.
\label{eq:L1-slope}
\end{equation}
Let $C_1^*$ solve $g_1(\mathbf R^*(C_1,0))=m_1+D$. The curve $\mathcal L_1$ runs from $(0,C_2(0))$ to $(C_1^*,0)$, with $C_2>0$ on $(0,C_1^*)$.

To rule out pairwise coexistence, we examine intersections of $\mathcal L_1$ and $\mathcal L_2$ in the positive quadrant, $C_1,C_2>0$. On $\mathcal L_1$, $g_1=m_1+D$, and the $\mathcal L_2$ balance gives
\begin{equation}
g_2=(m_2+D)\left[1+\tau C_1(m_1+D)\right].
\label{eq:g2-on-L1}
\end{equation}
Let $C_2=C_2(C_1)$ denote the parametrization of $\mathcal L_1$ in the positive quadrant. Define
\begin{equation}
Q(C_1)\equiv\frac{g_2(\mathbf R^*(C_1,C_2(C_1)))-(m_2+D)}{C_1}.
\label{eq:coexist}
\end{equation}
The function $Q$ measures the invader's excess per-capita growth above its zero-growth level $m_2+D$, normalized by $C_1$. Using the $\mathcal L_2$ balance on $\mathcal L_1$ gives
\begin{equation}
Q(C_1)=\tau(m_1+D)(m_2+D).
\label{eq:coexist-value}
\end{equation}
When $\mathcal L_1$ and $\mathcal L_2$ meet at $(C_1^*,0)$,
\begin{equation}
Q(C_1^*)=\frac{g_2(\mathbf R^*(C_1^*,0))-(m_2+D)}{C_1^*},
\qquad
\tau^{c}=\frac{Q(C_1^*)}{(m_1+D)(m_2+D)},
\label{eq:Q-boundary}
\end{equation}
which is equivalent to the invasion threshold Eq.~\eqref{eq:xcal-inv}.
When the local exclusion condition Eq.~\eqref{eq:xcal-inv} is satisfied, we assess global exclusion by examining the absence of a two-nullcline intersection in the positive quadrant.

Let $F_1\equiv g_1-(m_1+D)$ and $F_2\equiv\frac{g_2}{1+\tau C_1g_1}-(m_2+D).$
On $\mathcal L_1$,
\begin{equation}
F_2\Big|_{\mathcal L_1}
=\frac{C_1\left[Q(C_1)-\tau(m_1+D)(m_2+D)\right]}
{1+\tau C_1(m_1+D)}.
\label{eq:F2-Q}
\end{equation}
With $\phi'(C_1)=dC_2/dC_1|_{\mathcal L_1}=-F_{1,2}^{-1}F_{1,1} < 0$ and $F_{1,2}<0$, the coexistence Jacobian has
\begin{equation}
\det\mathbf J_{\rm coex}
=C_1C_2\left(F_{1,1}F_{2,2}-F_{1,2}F_{2,1}\right)
=-C_1C_2F_{1,2}\left(F_{2,1}+F_{2,2}\phi'\right)
=-C_1C_2F_{1,2}\frac{dF_2}{dC_1}\Big|_{\mathcal L_1}.
\label{eq:det-fold}
\end{equation}
At a coexistence root, Eq.~\eqref{eq:F2-Q} gives
\begin{equation}
\frac{dF_2}{dC_1}\Big|_{\mathcal L_1}
=\frac{C_1Q'(C_1)}{1+\tau C_1(m_1+D)}.
\label{eq:dF2-Q}
\end{equation}
Since $-F_{1,2}>0$ and the denominator is positive, Eq.~\eqref{eq:det-fold} gives
\begin{equation}
\operatorname{sgn}\det\mathbf J_{\rm coex}
=\operatorname{sgn}Q'(C_1).
\label{eq:det-sign}
\end{equation}
Hence $Q'(C_1)=0$ at an interior point is a fold, nondegenerate when $Q''(C_1)\ne0$. The $Q'>0$ branch ($\det>0$) is locally stable when the trace is negative; the $Q'<0$ branch is a saddle. When $Q$ has an interior maximum, the interval between the invasion boundary and the fold is the candidate local stability region
\begin{equation}
\frac{Q(C_1^*)}{(m_1+D)(m_2+D)}<\tau\le
\frac{Q_{\max}}{(m_1+D)(m_2+D)},
\qquad Q_{\max}=\max_{0<C_1\le C_1^*}Q(C_1).
\label{eq:window}
\end{equation}
When $Q_{\max}>Q(C_1^*)$, this interval identifies the parameter range in which an interior coexistence solution can occur; its upper endpoint corresponds to the fold. The candidate locally stable branch lies in the interior of this interval, subject to the trace condition, and therefore requires a strict upper inequality. This is a local-stability statement for the coexistence branch, not a claim that coexistence is absent below $\tau^c$: stable coexistence can occur below $\tau^c$, and when $Q$ is strictly increasing no fold occurs. The determinant argument is exact.

Equation~\eqref{eq:xcal-inv} is local. Global exclusion additionally requires: (i) consumer 1 invades the monoculture of consumer 2; (ii) no nullcline intersection above threshold; (iii) no periodic orbit of the reduced pair. For the Figs.~1-2 parameter set, numerical sampling indicates that $Q$ is strictly increasing on the sampled interval $0.001C_1^*\le C_1\le0.999C_1^*$ for each ordered pair of species, with sampled values below $Q(C_1^*)$; this is consistent with $Q_{\max}=Q(C_1^*)$ and hence with an empty candidate local stability region~\eqref{eq:window}. The boundary invasion rate $\lambda_{21}$ is positive, and the Dulac expression for $B=1/(C_1C_2)$,
\begin{equation}
\frac{\partial}{\partial C_1}\left(\frac{\dot C_1}{C_1C_2}\right)
+\frac{\partial}{\partial C_2}\left(\frac{\dot C_2}{C_1C_2}\right),
\label{eq:dulac}
\end{equation}
is negative on the sampled positive quadrant.
Scope: Eqs.~\eqref{eq:lambda-exact}--\eqref{eq:xcal-inv} exact for the full pair model; Eqs.~\eqref{eq:coexist}--\eqref{eq:det-sign} reduced-QSSA; global exclusion rests on the three numerical checks, not on the local calculation alone. As $\tau\to0$ ($K^T_{12}\to\infty$), Eq.~\eqref{eq:lambda-exact} gives $\lambda_{12}=g_2(\mathbf R^*)-(m_2+D)$; at $g_2(\mathbf R^*)=m_2+D$ the threshold~\eqref{eq:xcal-inv} vanishes.

\section{Stability of the exclusion state is independent of the detoxification parameters $V^{\mathrm{max}}$ and $K^{E}$}
\label{sec:exclusion-independence}

Only toxin edges $k\to i$ with $k<i$, together with the associated detoxifiers $E_{kij}$ for $j\ne k,i$, are retained; all reverse edges are absent. At the exclusion equilibrium with consumer densities $(C_1^*,0,0)$, the retained toxin edges follow the three-consumer hierarchy: $K^{T}_{ki}=K^{T}$ for $k<i$, and $\phi_{i\alpha}>0$. Species 1 is uninhibited, so its steady-state growth and resource balance give
\begin{equation}
g_1(\mathbf R^*)=m_1+D,
\qquad
D\left(K_\alpha-R_\alpha^*\right)
=\frac{\phi_{1\alpha}C_1^*f_{1\alpha}(R_\alpha^*)}{w_1}.
\label{eq:excl-resident-equilibrium}
\end{equation}
The corresponding steady-state toxin and detoxifier concentrations are
\begin{equation}
\begin{aligned}
T_{12}^*=T_{13}^*&=\frac{\xi_T C_1^*g_1^*}{D},
&
T_{23}^*&=0,\\
E_{123}^*=E_{132}^*&=0,
&
E_{231}^*&=\frac{\xi_E C_1^*g_1^*}{D}.
\end{aligned}
\label{eq:excl-state}
\end{equation}
The growth rates $g_2(\mathbf R^*)$ and $g_3(\mathbf R^*)$ need not vanish; they enter the invasion eigenvalues $\lambda_{12}$ and $\lambda_{13}$ defined in Eq.~\eqref{eq:lambda-excl}.

We next partition the Jacobian by the variable groups $\mathbf C,\mathbf R,\mathbf T,\mathbf E$. At the exclusion equilibrium its block structure is
\begin{equation}
\setlength{\arraycolsep}{4pt}
\begin{array}{c|cccc}
 & C & R & T & E\\ \hline
C & \mathbf J_{CC} & \mathbf J_{CR} & \mathbf 0 & \mathbf 0\\
R & \mathbf J_{RC} & \mathbf J_{RR} & \mathbf 0 & \mathbf 0\\
T & \mathbf J_{TC} & \mathbf J_{TR} & \mathbf J_{TT} & \mathbf J_{TE}\\
E & \mathbf J_{EC} & \mathbf J_{ER} & \mathbf 0 & \mathbf J_{EE}
\end{array}.
\label{eq:J-4x4}
\end{equation}
The consumer equations contain toxin and detoxifier terms multiplied by consumer abundances, which vanish for species 2 and 3; species 1 is uninhibited. Hence $\mathbf J_{CT}=\mathbf J_{CE}=\mathbf 0$. The resource and detoxifier equations contain no toxin terms, so $\mathbf J_{RT}=\mathbf J_{RE}=\mathbf J_{ET}=\mathbf 0$. The remaining couplings need not vanish: toxin and detoxifier production depends on $C,R$, and toxin degradation depends on $E$. Ordering the variables as $(C,R;T,E)$ and using these zero blocks gives the block lower-triangular Jacobian
\begin{equation}
\mathbf J=
\begin{pmatrix}
\mathbf J_{CR} & \mathbf 0\\
\mathbf J_{\mathrm{TE,CR}} & \mathbf J_{\mathrm{TE,diag}}
\end{pmatrix}.
\label{eq:J-block}
\end{equation}
Its upper-left block, $\mathbf J_{CR}$, is the full Jacobian of the combined consumer--resource subsystem. In this exclusion-state construction, $\mathbf J_{CR}$ denotes that full block; in Eq.~\eqref{eq:J-4x4}, it denoted the $C$-row/R-column subblock. Its lower-right diagonal block is
\begin{equation}
\mathbf J_{\mathrm{TE,diag}}
=
\begin{pmatrix}
\mathbf J_{TT}&\mathbf J_{TE}\\
\mathbf 0&\mathbf J_{EE}
\end{pmatrix}.
\label{eq:J-TE-block}
\end{equation}
Here $\mathbf J_{\mathrm{TE,CR}}$ represents the couplings from $C,R$ to $T,E$. This matrix is block lower triangular, so its characteristic polynomial is the product of the characteristic polynomials of its diagonal blocks. Therefore
\begin{equation}
\operatorname{spec}\mathbf J
=
\operatorname{spec}\mathbf J_{CR}
\ \cup\
\operatorname{spec}
\begin{pmatrix}
\mathbf J_{TT}&\mathbf J_{TE}\\
\mathbf 0&\mathbf J_{EE}
\end{pmatrix}.
\label{eq:J-split}
\end{equation}

\paragraph*{Consumer--resource block.}
With rows and columns ordered as $(C_1,C_2,C_3;R_1,\ldots,R_{S_R})$, the consumer--resource block is
\begin{equation}
\mathbf J_{CR}=
\begin{pmatrix}
\operatorname{diag}(0,\lambda_{12},\lambda_{13})
&
\left(
\dfrac{\partial\dot C_1}{\partial R_\alpha}
\right)_{\!\alpha}
\\[10pt]
\left(
\dfrac{\partial\dot R_\alpha}{\partial C_i}
\right)_{\!\alpha i}
&
\operatorname{diag}\left(
\dfrac{\partial\dot R_\alpha}{\partial R_\alpha}
\right)
\end{pmatrix}.
\label{eq:J-CR}
\end{equation}
In this block, the rows for $C_2$ and $C_3$ contain only their diagonal entries: every term in the $C_i$ equation carries a factor $C_i$, and these abundances vanish at the exclusion equilibrium. The $(1,1)$ entry is equilibrium-dependent: it equals $\partial\dot C_1/\partial C_1=g_1-(m_1+D)$, which is zero at the equilibrium. The entries $\partial\dot R_\alpha/\partial C_i$ need not vanish at $C_2=C_3=0$ because consumer abundances multiply resource loads. The relevant derivatives are
\begin{equation}
\begin{aligned}
\frac{\partial\dot C_1}{\partial R_\alpha}
&=
C_1^*\phi_{1\alpha}\mu^{\max}_1
\frac{K^M}{(K^M+R_\alpha^*)^2}>0,
\\
\frac{\partial\dot R_\alpha}{\partial C_i}
&=
-\phi_{i\alpha}
\frac{f_{i\alpha}(R_\alpha^*)}{w_i}<0,
\\
\frac{\partial\dot R_\alpha}{\partial R_\alpha}
&=
-D
-\phi_{1\alpha}C_1^*
\frac{\mu^{\max}_1}{w_1}
\frac{K^M}{(K^M+R_\alpha^*)^2}<0.
\end{aligned}
\label{eq:J-CR-entries}
\end{equation}
Consequently, the diagonal entries in the $C_2$ and $C_3$ rows are two exact invader eigenvalues of $\mathbf J_{CR}$:
\begin{equation}
\begin{aligned}
\lambda_{12}
&=
\frac{g_2(\mathbf R^*)}
{1+T_{12}^*/K^{T}_{12}}
-(m_2+D),
\\
\lambda_{13}
&=
\frac{g_3(\mathbf R^*)}
{1+T_{13}^*/K^{T}_{13}}
-(m_3+D).
\end{aligned}
\label{eq:lambda-excl}
\end{equation}
These are also eigenvalues of the full Jacobian $\mathbf J$.

\paragraph*{Resident and resources.}
The remaining eigenvalues are those of the resident--resource subsystem, formed by consumer 1 and the resources. Species 2 and 3 are absent and do not enter this block. Ordering the coordinates as $(C_1,R_1,\ldots,R_{S_R})$, we write this block as
\begin{equation}
\mathbf J_{\mathrm{res}}=
\begin{pmatrix}
0
&
\dfrac{\partial\dot C_1}{\partial R_1}
&
\cdots
&
\dfrac{\partial\dot C_1}{\partial R_{S_R}}
\\[8pt]
\dfrac{\partial\dot R_1}{\partial C_1}
&
\dfrac{\partial\dot R_1}{\partial R_1}
& &0\\
\vdots&&\ddots&\\[2pt]
\dfrac{\partial\dot R_{S_R}}{\partial C_1}
&0&&
\dfrac{\partial\dot R_{S_R}}{\partial R_{S_R}}
\end{pmatrix}.
\label{eq:J-res}
\end{equation}
Let $\Lambda$ denote an eigenvalue. The characteristic equation of $\mathbf J_{\mathrm{res}}$ is
\begin{equation}
\begin{aligned}
0={}&
\Lambda
\prod_\alpha
\left(
\Lambda-\frac{\partial\dot R_\alpha}{\partial R_\alpha}
\right)
\\
&+
\sum_\alpha
\frac{\partial\dot C_1}{\partial R_\alpha}
\left(
-\frac{\partial\dot R_\alpha}{\partial C_1}
\right)
\prod_{\beta\ne\alpha}
\left(
\Lambda-\frac{\partial\dot R_\beta}{\partial R_\beta}
\right).
\end{aligned}
\label{eq:charpoly-excl}
\end{equation}
If $\Lambda$ is not a diagonal resource entry $\partial\dot R_\alpha/\partial R_\alpha$, dividing Eq.~\eqref{eq:charpoly-excl} by the resource factors gives
\begin{equation}
\Lambda+
\sum_\alpha
\frac{
(\partial\dot C_1/\partial R_\alpha)
(-\partial\dot R_\alpha/\partial C_1)
}{
\Lambda-\partial\dot R_\alpha/\partial R_\alpha
}
=0.
\label{eq:charpoly-divided}
\end{equation}
Taking real parts,
\begin{equation}
\operatorname{Re}\Lambda
+
\sum_\alpha
\frac{
(\partial\dot C_1/\partial R_\alpha)
(-\partial\dot R_\alpha/\partial C_1)
\left(
\operatorname{Re}\Lambda-
\partial\dot R_\alpha/\partial R_\alpha
\right)
}{
\left|
\Lambda-\partial\dot R_\alpha/\partial R_\alpha
\right|^2
}
=0.
\label{eq:realpart}
\end{equation}
For $\operatorname{Re}\Lambda\ge0$, the first term is nonnegative and each summand in the sum is strictly positive by Eq.~\eqref{eq:J-CR-entries}. The left-hand side therefore cannot vanish. The exceptional values excluded from this division, $\Lambda=\partial\dot R_\alpha/\partial R_\alpha$, are strictly negative; any eigenvalue of this form therefore also has strictly negative real part. Hence $\mathbf J_{\mathrm{res}}$ is Hurwitz for every $S_R$ and every admissible parameter set.

\paragraph*{Toxin and detoxifier block.}
For the $(T,E)$ block in Eq.~\eqref{eq:J-split}, ordering the toxin variables as $(T_{12},T_{13},T_{23})$ and the detoxifier variables as $(E_{123},E_{132},E_{231})$, the diagonal blocks are
\begin{equation}
\mathbf J_{TT}
=
\operatorname{diag}
\left(
-D,\,-D,\,-D-E_{231}^*h'(0)
\right),
\qquad
\mathbf J_{EE}=-D\mathbf 1_3,
\label{eq:J-TT-EE}
\end{equation}
where $\mathbf 1_3$ is the $3\times3$ identity matrix.
The nonzero entries of $\mathbf J_{TE}$ are the derivatives of toxin degradation with respect to the corresponding detoxifiers:
\begin{equation}
\mathbf J_{TE}
=
\begin{pmatrix}
-h(T_{12}^*)&0&0\\
0&-h(T_{13}^*)&0\\
0&0&0
\end{pmatrix}.
\label{eq:J-TE}
\end{equation}
Here $E_{231}$ is present and acts on the toxin variable $T_{23}$, which is zero on this branch. The Michaelis--Menten function and its derivative at zero are
\begin{equation}
h(T)=\frac{V^{\mathrm{max}}T}{K^{E}+T},
\qquad
h(0)=0,
\qquad
h'(0)=\frac{V^{\mathrm{max}}}{K^{E}}.
\label{eq:lambda-mm}
\end{equation}
Because this block is block upper triangular, its spectrum is the union of the spectra of $\mathbf J_{TT}$ and $\mathbf J_{EE}$ and does not depend on $\mathbf J_{TE}$:
\begin{equation}
\begin{aligned}
\operatorname{spec}
\begin{pmatrix}
\mathbf J_{TT}&\mathbf J_{TE}\\
\mathbf 0&\mathbf J_{EE}
\end{pmatrix}
=
\big\{
&-D,-D,-(D+E_{231}^*V^{\mathrm{max}}/K^{E}),\\
&-D,-D,-D
\big\}.
\end{aligned}
\label{eq:full-jac-entries}
\end{equation}
Thus all six eigenvalues are strictly negative for positive parameters.

\paragraph*{Spectrum and stability.}
Combining the two invader eigenvalues $\lambda_{12}$ and $\lambda_{13}$, the spectrum of $\mathbf J_{\mathrm{res}}$, and the toxin--detoxifier spectrum gives
\begin{equation}
\begin{aligned}
\operatorname{spec}\mathbf J
={}&
\{\lambda_{12},\lambda_{13}\}
\ \cup\ \operatorname{spec}\mathbf J_{\mathrm{res}}
\\
&\cup
\big\{
-D,-D,-(D+E_{231}^*V^{\mathrm{max}}/K^{E}),
-D,-D,-D
\big\},
\end{aligned}
\label{eq:excl-criterion}
\end{equation}
where every eigenvalue of $\mathbf J_{\mathrm{res}}$ lies in the open left half-plane. If $\lambda_{12}$ and $\lambda_{13}$ are both nonzero (the hyperbolic case), the exclusion state is locally asymptotically stable if and only if
\begin{equation}
\lambda_{12}<0
\qquad\text{and}\qquad
\lambda_{13}<0.
\label{eq:excl-criterion-2}
\end{equation}
If either invader eigenvalue is zero, the linearization is inconclusive.

$V^{\mathrm{max}}$ and $K^{E}$ enter the full spectrum only through $-(D+E_{231}^*V^{\mathrm{max}}/K^{E})<0$. Since $E_{123}=E_{132}=0$ and $T_{23}^*=0$, neither the resident--resource block nor the invader eigenvalues depend on a detoxification rate. The stability criterion is therefore independent of $V^{\mathrm{max}}$ and $K^{E}$. This analysis does not use the quasi-steady-state approximation introduced in Sec.~\ref{sec:tauc}.

\section{Bifurcations of the coexistence equilibrium}
\label{sec:gamma-sn}
For three consumers at coexistence ($C_i>0$), a fold corresponds to a zero eigenvalue $\lambda=0$ of the full Jacobian $\mathbf J$, and a Hopf point corresponds to a purely imaginary pair $\lambda=\pm i\omega$ ($\omega>0$). Both conditions follow from the Schur complement of $\lambda\mathbf 1-\mathbf J$.

\paragraph*{Jacobian.}
Write the consumer equations as $\dot C_i=C_i\mathcal F_i(\mathbf C,\mathbf R,\mathbf T,\mathbf E)$, with
\begin{equation}
\mathcal F_i=\frac{g_i(\mathbf R)}{I_i(\mathbf T)}-m_i-D,
\qquad
I_i(\mathbf T)=\prod_{k\ne i}\left(1+\frac{T_{ki}}{K^{T}_{ki}}\right),
\label{eq:coex-F}
\end{equation}
and let $\boldsymbol{\mathcal F}=(\mathcal F_1,\mathcal F_2,\mathcal F_3)$. At the coexistence equilibrium, $\mathcal F_i=0$. At fixed $(\mathbf R,\mathbf T,\mathbf E)$, $\mathcal F_i$ does not depend on $\mathbf C$. Therefore
\begin{equation}
\frac{\partial\dot C_i}{\partial C_j}\Big|_{\mathbf R,\mathbf T,\mathbf E}
=\delta_{ij}\mathcal F_i+C_i\frac{\partial\mathcal F_i}{\partial C_j}
=0,
\label{eq:JCC-zero}
\end{equation}
and hence
\begin{equation}
\mathbf J_{CC}=\mathbf 0.
\label{eq:JCC}
\end{equation}
In the ordering $(\mathbf C,\mathbf R,\mathbf T,\mathbf E)$, the Jacobian is written with subscripts following the block-row/block-column convention.
\begin{equation}
\mathbf J=
\begin{pmatrix}
\mathbf 0 & \mathbf J_{CR} & \mathbf J_{CT} & \mathbf 0\\
\mathbf J_{RC} & \mathbf J_{RR} & \mathbf 0 & \mathbf 0\\
\mathbf J_{TC} & \mathbf J_{TR} & \mathbf J_{TT} & \mathbf J_{TE}\\
\mathbf J_{EC} & \mathbf J_{ER} & \mathbf 0 & \mathbf J_{EE}
\end{pmatrix}.
\label{eq:fullJ}
\end{equation}
The zero blocks arise because consumer growth has no direct detoxifier dependence, the resource equations contain neither toxin nor detoxifier terms, and the detoxifier equations contain no toxin terms. At coexistence, the nonzero blocks are
\begin{equation}
\begin{aligned}
(\mathbf J_{CR})_{i\alpha}&=\frac{C_i\phi_{i\alpha}f'_{i\alpha}}{I_i},&
(\mathbf J_{CT})_{i,ki}&=-\frac{C_i g_i}{I_i(K^{T}_{ki}+T_{ki})},\\
(\mathbf J_{RC})_{\alpha i}&=-\frac{\phi_{i\alpha}f_{i\alpha}}{w_i},&
(\mathbf J_{RR})_{\alpha\alpha}&=-D-\sum_i\frac{\phi_{i\alpha}C_i f'_{i\alpha}}{w_i},\\
(\mathbf J_{TC})_{ki,l}&=\xi_T g_k\delta_{kl},&
(\mathbf J_{TR})_{ki,\alpha}&=\xi_T C_k\phi_{k\alpha}f'_{k\alpha},\\
(\mathbf J_{TT})_{ki,ki}&=-D-\sum_j E_{kij}h'(T_{ki}),&
(\mathbf J_{TE})_{ki,kij}&=-h(T_{ki}),\\
(\mathbf J_{EC})_{kij,l}&=\xi_E g_j\delta_{jl},&
(\mathbf J_{ER})_{kij,\alpha}&=\xi_E C_j\phi_{j\alpha}f'_{j\alpha},\\
(\mathbf J_{EE})_{kij,kij}&=-D,
\end{aligned}
\label{eq:J-entries}
\end{equation}
where $f'_{i\alpha}=\mu^{\max}_iK^M/(K^M+R_\alpha)^2$, $f'_{k\alpha}$ and $f'_{j\alpha}$ are defined analogously, and
\begin{equation}
h(T_{ki})=\frac{V^{\mathrm{max}}T_{ki}}{K^E+T_{ki}},
\qquad
(\mathbf J_{TE})_{ki,kij}=-h(T_{ki}).
\label{eq:JTE-entry}
\end{equation}
All entries are evaluated at the coexistence equilibrium.

\paragraph*{Schur reduction.}
Partition the variables as $\mathbf C$ and $Z=(\mathbf R,\mathbf T,\mathbf E)$:
\begin{equation}
\mathbf J=
\begin{pmatrix}
\mathbf J_{CC} & \mathbf J_{CZ}\\
\mathbf J_{ZC} & \mathbf J_{ZZ}
\end{pmatrix}
=
\begin{pmatrix}
\mathbf 0 & \mathbf J^{(12)}\\
\mathbf J^{(21)} & \mathbf J^{(22)}
\end{pmatrix},
\label{eq:J-partition}
\end{equation}
with
\begin{equation}
\mathbf J^{(12)}=\begin{pmatrix}\mathbf J_{CR}&\mathbf J_{CT}&\mathbf 0\end{pmatrix},
\qquad
\mathbf J^{(21)}=\begin{pmatrix}\mathbf J_{RC}\\ \mathbf J_{TC}\\ \mathbf J_{EC}\end{pmatrix},
\qquad
\mathbf J^{(22)}=\mathbf J_{ZZ}.
\label{eq:Mlambda}
\end{equation}
In the ordering $(\mathbf R,\mathbf T,\mathbf E)$,
\begin{equation}
\mathbf J^{(22)}=
\begin{pmatrix}
\mathbf J_{RR}&\mathbf 0&\mathbf 0\\
\mathbf J_{TR}&\mathbf J_{TT}&\mathbf J_{TE}\\
\mathbf J_{ER}&\mathbf 0&\mathbf J_{EE}
\end{pmatrix}.
\label{eq:J22-block}
\end{equation}
Its diagonal blocks have eigenvalues with strictly negative real parts: $\mathbf J_{RR}$ is diagonal (Eq.~\eqref{eq:J-entries}), $\mathbf J_{EE}=-D\mathbf 1$, and the $(\mathbf T,\mathbf E)$ block, which is block upper triangular, has diagonal entries $-D-\sum_jE_{kij}h'(T_{ki})$ and $-D$. Hence
\begin{equation}
\det(i\omega\mathbf 1-\mathbf J^{(22)})\ne0
\quad\text{for all }\omega>0.
\label{eq:J22-invertible}
\end{equation}
For $\lambda$ with $\lambda\mathbf 1-\mathbf J^{(22)}$ invertible, the Schur-complement identity~\cite{2013_HornJohnson_MatrixAnalysis} gives
\begin{equation}
\det(\lambda\mathbf 1-\mathbf J)
=\det(\lambda\mathbf 1-\mathbf J^{(22)})\,
\det\mathbf M(\lambda),
\label{eq:detidentity}
\end{equation}
with
\begin{equation}
\mathbf M(\lambda)
=\lambda\mathbf 1-\mathbf J^{(12)}
\bigl(\lambda\mathbf 1-\mathbf J^{(22)}\bigr)^{-1}
\mathbf J^{(21)}.
\label{eq:M-def}
\end{equation}
Since the diagonal blocks above have strictly negative spectra, $\mathbf J^{(22)}$ has no zero eigenvalue. Setting $\lambda=0$ in Eq.~\eqref{eq:M-def} gives
\begin{equation}
\mathbf M(0)=+\mathbf J^{(12)}\bigl(\mathbf J^{(22)}\bigr)^{-1}\mathbf J^{(21)}.
\label{eq:M0}
\end{equation}
On the steady-state branch $Z=Z(\mathbf C)$, with $\dot{\mathbf R}=\dot{\mathbf T}=\dot{\mathbf E}=0$, implicit differentiation gives
\begin{equation}
\frac{\mathrm d Z}{\mathrm d\mathbf C}
=-\bigl(\mathbf J^{(22)}\bigr)^{-1}\mathbf J^{(21)}.
\label{eq:dZ-dC}
\end{equation}
By Eq.~\eqref{eq:JCC}, the reduced consumer Jacobian is
\begin{equation}
\mathbf J^{\mathrm{eff}}
\equiv\frac{\partial\dot{\mathbf C}}{\partial\mathbf C}\Big|_{Z(\mathbf C)}
=\mathbf J_{CC}-\mathbf J^{(12)}\bigl(\mathbf J^{(22)}\bigr)^{-1}\mathbf J^{(21)}
=-\mathbf M(0).
\label{eq:Jeff0}
\end{equation}
Thus $\mathbf J^{\mathrm{eff}}$ is the Schur complement evaluated at $\lambda=0$; a Hopf bifurcation at $\omega>0$ is instead governed by the frequency-dependent $\mathbf M(i\omega)$, not by $\mathbf J^{\mathrm{eff}}$. Define $\widehat{\mathcal F}_i(\mathbf C,\gamma)\equiv\mathcal F_i(\mathbf C,Z(\mathbf C),\gamma)$ and $\mathbf f_i(\mathbf C,\gamma)\equiv C_i\widehat{\mathcal F}_i(\mathbf C,\gamma)$. At coexistence, $\widehat{\mathcal F}_i=0$ and $\mathbf J^{\mathrm{eff}}=D_{\mathbf C}\mathbf f=\operatorname{diag}(\mathbf C^\ast)D_{\mathbf C}\widehat{\boldsymbol{\mathcal F}}$.

\paragraph*{Fold.}
At $\lambda=0$, Eq.~\eqref{eq:detidentity} gives
\begin{equation}
\det\mathbf J=0
\iff
\det\mathbf J^{\mathrm{eff}}=0.
\label{eq:sn-det}
\end{equation}
Because $\mathbf J^{\mathrm{eff}}$ is a $3\times3$ matrix, its characteristic polynomial is
\begin{equation}
\det(\lambda\mathbf 1-\mathbf J^{\mathrm{eff}})
=\lambda^3+a_1\lambda^2+a_2\lambda+a_3,
\qquad
a_3=-\det\mathbf J^{\mathrm{eff}}.
\label{eq:sn-cubic}
\end{equation}
Thus $\lambda=0$ is an eigenvalue if and only if $a_3=0$:
\begin{equation}
a_3=0.
\label{eq:sn-zero}
\end{equation}
At $a_3=0$, the other two eigenvalues solve $\lambda^2+a_1\lambda+a_2=0$ and have negative real parts if and only if
\begin{equation}
a_1>0,\qquad a_2>0.
\label{eq:sn-Hurwitz}
\end{equation}
The Routh--Hurwitz conditions for all three eigenvalues of the cubic to have negative real parts are $a_1>0$, $a_3>0$, and $a_1a_2>a_3$. The condition $a_3=0$ alone does not distinguish a saddle-node from a transcritical or boundary bifurcation; here $C_i>0$, so no boundary $C_i=0$ is crossed. A saddle-node additionally requires a simple zero eigenvalue, right and left null vectors $\mathbf v,\mathbf w$ satisfying
\begin{equation}
\mathbf J^{\mathrm{eff}}\mathbf v=\mathbf 0,\qquad
\mathbf w^{\mathsf T}\mathbf J^{\mathrm{eff}}=\mathbf 0,\qquad
\mathbf w^{\mathsf T}\mathbf v=1,
\label{eq:sn-nullvectors}
\end{equation}
a nonzero quadratic coefficient
\begin{equation}
\mathbf w^{\mathsf T}D_{\mathbf C}^2\mathbf f[\mathbf v,\mathbf v]\ne0,
\label{eq:sn-quadratic}
\end{equation}
and parameter transversality
\begin{equation}
\mathbf w^{\mathsf T}\partial_\gamma\mathbf f\ne0,
\qquad
\gamma\equiv\frac{V^{\mathrm{max}}\xi_E}{D}.
\label{eq:sn-transversality}
\end{equation}
The center-manifold normal form is then
\begin{equation}
\dot x=\nu(\gamma-\gamma_c)+c x^2+O(x^3),\qquad \nu\ne0,\ c\ne0,
\label{eq:sn-normalform}
\end{equation}
a saddle-node with opposite branch stability. For the parameter set used here, the fold is located by continuation of the coexistence branch, with nondegeneracy checked numerically; it is an interior coexistence state ($C_i>0$), not a boundary transcritical point. At the fold, the normal-form coefficients are
\begin{equation}
\begin{aligned}
c&=\frac12\,\mathbf w^{\mathsf T}D_{\mathbf C}^2\mathbf f[\mathbf v,\mathbf v]
=\frac12\sum_i w_i C_i^\ast D_{\mathbf C}^2\widehat{\mathcal F}_i[\mathbf v,\mathbf v],\\
\nu&=\mathbf w^{\mathsf T}\partial_\gamma\mathbf f
=\sum_i w_i C_i^\ast\partial_\gamma\widehat{\mathcal F}_i.
\end{aligned}
\label{eq:sn-cnu}
\end{equation}
Here $D_{\mathbf C}$ differentiates along the quasi-steady branch; the second equalities use $D_{\mathbf C}\widehat{\boldsymbol{\mathcal F}}\mathbf v=\mathbf 0$ at the fold (since $\operatorname{diag}(\mathbf C^\ast)D_{\mathbf C}\widehat{\boldsymbol{\mathcal F}}\mathbf v=\mathbf J^{\mathrm{eff}}\mathbf v=\mathbf 0$ and $C_i^\ast>0$). The two branches and the full-Jacobian slow eigenvalue are
\begin{equation}
x_\pm=\pm\sqrt{-\frac{\nu(\gamma-\gamma_c)}{c}},\qquad
\lambda_{\mathrm{slow}}=2c x_\pm
=\pm2\sqrt{-c\nu(\gamma-\gamma_c)}
+O(\gamma-\gamma_c).
\label{eq:sn-slow-eigenvalue}
\end{equation}
With $A\equiv2\sqrt{-c\nu\gamma_c}$, $\lambda_{\mathrm{slow}}=\pm A\sqrt{(\gamma-\gamma_c)/\gamma_c}+O(\gamma-\gamma_c)$.

\paragraph*{Hopf.}
Set $\lambda=i\omega$ ($\omega>0$) in Eq.~\eqref{eq:detidentity}:
\begin{equation}
\det(i\omega\mathbf 1-\mathbf J)
=\det(i\omega\mathbf 1-\mathbf J^{(22)})\,
\det\mathbf M(i\omega).
\label{eq:hopf-det}
\end{equation}
Since the first factor is nonzero by Eq.~\eqref{eq:J22-invertible}, the Hopf condition is exactly
\begin{equation}
\det\mathbf M(i\omega)=0,
\qquad\omega>0,
\label{eq:hopf-full}
\end{equation}
or, equivalently,
\begin{equation}
\operatorname{Re}\det\mathbf M(i\omega)=0,
\qquad
\operatorname{Im}\det\mathbf M(i\omega)=0.
\label{eq:hopf-realimag}
\end{equation}
These are two real equations for $\omega$ and one control parameter, imposed on the frequency-dependent matrix $\mathbf M(i\omega)$, not on $\mathbf J^{\mathrm{eff}}=-\mathbf M(0)$: the resolvent is frequency dependent, so the nonzero eigenvalues of $\mathbf J$ are not eigenvalues of a fixed reduced matrix. The imaginary pair must be simple, no other eigenvalue may lie on the imaginary axis, and the pair must cross transversally:
\begin{equation}
\frac{\mathrm d}{\mathrm d\gamma}\operatorname{Re}\lambda(\gamma)\Big|_{\gamma^{\mathrm H}}\ne0.
\label{eq:hopf-transversality}
\end{equation}
The first Lyapunov coefficient $l_1$ determines whether the Hopf bifurcation is subcritical or supercritical and the stability of the bifurcating periodic orbit; it does not determine the existence of the Hopf bifurcation. For the parameter set used here, the eigenvalue and transversality conditions are checked numerically.

\paragraph*{Scope.}
The fold is the $\lambda=0$ existence boundary of the coexistence branch, and the Hopf point is its $\lambda=\pm i\omega$ stability boundary. Their ordering along the branch and the stability of the intervening segment depend on the parameters and must be assessed numerically; a fold alone does not imply branch stability. The Schur-complement identity, the block signs in Eq.~\eqref{eq:J-entries}, and the reductions to $\mathbf J^{\mathrm{eff}}$ and $\mathbf M(i\omega)$ are exact full-Jacobian statements that do not rely on the quasi-steady-state approximation of Sec.~\ref{sec:tauc}. The coefficients $c$ and $\nu$ are computed from the QSSA-reduced field $\mathbf f$, in which $\widehat{\mathcal F}_i$ includes the resource and toxin responses along the quasi-steady branch; the spectral identities remain full-Jacobian statements. The numerical fold and Hopf locations, and the transversality signs, depend on the parameter set.

\section{Reduction to the classical HOI form}
\label{sec:effhoi}

We reduce the mechanistic model of Eq.~(1) to
\begin{equation}
\dot C_i\simeq C_i\left[\kappa_i-\sum_j B_{ij}C_j+\sum_{j\neq i}\sum_{k\neq i,j}H_{ijk}C_jC_k\right].
\label{eq:effhoi-target}
\end{equation}
We eliminate $(\mathbf R,\mathbf T,\mathbf E)$ locally on the equilibrium branch by the implicit function theorem, expand the reduced per-capita growth to second order about $C=0$, and project the quadratic part onto distinct-species terms. The result is a distinct-species HOI approximation, not the full quadratic Taylor polynomial: repeated-index terms ($Q_{jjj}C_j^2$, $2Q_{jij}C_iC_j$) are of the same $O(C^2)$ order as the retained terms and are omitted by the projection, not assumed small. At $C=0$, the chemical equilibrium is explicit and its Jacobian is diagonal and nonsingular, so the implicit function theorem applies. Each coefficient is an exact derivative at $C=0$ and is independent of any coexistence equilibrium; the Monod and Michaelis--Menten responses are kept throughout, with no weak-depletion, weak-inhibition, or unsaturated-toxin expansion. An expansion about $C^\ast$ would give a zero constant term and state-dependent coefficients; the first-order information is already in $\mathbf J^{\mathrm{eff}}$ (Sec.~\ref{sec:gamma-sn}).

\paragraph*{Implicit elimination.}
Write $z=(\mathbf R,\mathbf T,\mathbf E)$ and denote the $z$-block of Eq.~(1) by $\dot z=F(z,C)$. At the empty state $C^\ast=0$, $z^\ast=(\mathbf K,\mathbf 0,\mathbf 0)$, and
\begin{equation}
\mathbf A\equiv\left.\frac{\partial F}{\partial z}\right|_{(K,0,0)}
=\operatorname{diag}\Bigl(-D\mathbf 1_R,\,-D\mathbf 1_T,\,-D\mathbf 1_E\Bigr),
\qquad
\det\mathbf A=(-D)^{S_R+S_T+S_E}\neq0.
\label{eq:effhoi-A}
\end{equation}
Here $\mathbf 1_R,\mathbf 1_T,\mathbf 1_E$ are identity matrices of the indicated sizes, and $S_T,S_E$ count the directed toxin and detoxifier variables. Since $F$ is $C^k$ and $\mathbf A$ is invertible, the implicit function theorem gives neighborhoods $\mathcal V$ of $C=0$ and $\mathcal W$ of $z^\ast$, and a unique $C^k$ map $\Phi:\mathcal V\to\mathcal W$ satisfying $F(\Phi(C),C)=0$. This is a local uniqueness statement near the empty state, not a count of positive coexistence equilibria.

\paragraph*{Reduced field.}
On the equilibrium branch $z=\Phi(C)$, the consumer dynamics is $\dot C_j=C_j\mathcal F_j(C)$, with
\begin{equation}
\mathcal F_j(C)=\frac{g_j(\mathbf R(C))}{I_j(C)}-m_j-D ,
\qquad
I_j(C)\equiv\prod_{i\neq j}\Bigl(1+\frac{T_{ij}(C)}{K^{T}_{ij}}\Bigr).
\label{eq:effhoi-G}
\end{equation}
Here $I_j(C)$ is the multiplicative inhibition factor. Expanding about $C=0$ gives
\begin{equation}
\mathcal F_j(C)=\mathcal F_j(0)+\sum_i\left.\frac{\partial\mathcal F_j}{\partial C_i}\right|_0C_i
+\frac12\sum_{i,k}\left.\frac{\partial^2\mathcal F_j}{\partial C_i\partial C_k}\right|_0C_iC_k
+O(\|C\|^3).
\label{eq:effhoi-Taylor}
\end{equation}
The quadratic part consists of distinct-species terms ($i\ne j$, $k\ne j$, $i\ne k$) and repeated-index terms ($Q_{jjj}C_j^2$, $2Q_{jij}C_iC_j$), both $O(C^2)$. Comparing with Eq.~\eqref{eq:effhoi-target} defines
\begin{equation}
\kappa_j=\mathcal F_j(0)=g_j^0-m_j-D ,
\qquad
B_{ji}=-\left.\frac{\partial\mathcal F_j}{\partial C_i}\right|_0 ,
\qquad
Q_{jik}=\frac12\left.\frac{\partial^2\mathcal F_j}{\partial C_i\partial C_k}\right|_0 ,
\label{eq:effhoi-kappa}
\end{equation}
where $g_j^0\equiv g_j(\mathbf R)$ is evaluated at $R_\alpha=K_\alpha$.

\paragraph*{Chemical derivatives.}
To evaluate Eq.~\eqref{eq:effhoi-kappa}, we solve the chemical balances at $C=0$. The detoxifier balance gives $E_{ijk}=(\xi_E/D)C_kg_k$ for the detoxifier of $T_{ij}$ produced by $k$. The toxin balance is
\begin{equation}
D\,T_{ij}+\Bigl(\sum_{k\neq i,j}\frac{\xi_E}{D}C_kg_k\Bigr)\frac{V^{\mathrm{max}}T_{ij}}{K^{E}+T_{ij}}=\xi_TC_ig_i.
\label{eq:effhoi-X-balance}
\end{equation}
Differentiating $F(\Phi(C),C)=0$ once and twice at $C=0$ ($R_\alpha=K_\alpha$, $T_{ij}=E_{ijk}=0$) makes every derivative explicit. The resource block has $\partial\dot R_\alpha/\partial R_\alpha=-D$ and $\partial\dot R_\alpha/\partial C_i=-(\phi_{i\alpha}/w_{i\alpha})f_{i\alpha}(K_\alpha)$, giving
\begin{equation}
\frac{\partial R_\alpha}{\partial C_i}=-\frac{1}{D}\frac{\phi_{i\alpha}}{w_{i\alpha}}f_{i\alpha}(K_\alpha),
\qquad
\frac{\partial^2R_\alpha}{\partial C_i\partial C_k}
=\frac{1}{D^2}\frac{\phi_{i\alpha}\phi_{k\alpha}}{w_{i\alpha}w_{k\alpha}}
\Bigl[f'_{i\alpha}(K_\alpha)f_{k\alpha}(K_\alpha)+f'_{k\alpha}(K_\alpha)f_{i\alpha}(K_\alpha)\Bigr].
\label{eq:effhoi-Rder}
\end{equation}
For the toxin block, $h(T)=h'(0)T+O(T^2)$ and
\begin{equation}
\frac{\partial T_{ij}}{\partial C_i}=\frac{\xi_Tg_i^0}{D},
\qquad
\frac{\partial^2T_{ij}}{\partial C_i\partial C_k}
=\frac{\xi_T}{D}\frac{\partial g_i}{\partial C_k}
-\frac{\xi_T}{D^2}\frac{\gamma}{K^{E}}g_i^0g_k^0,
\qquad
\frac{\partial g_i}{\partial C_k}=\sum_\alpha\phi_{i\alpha}f'_{i\alpha}(K_\alpha)\frac{\partial R_\alpha}{\partial C_k},
\label{eq:effhoi-Xder}
\end{equation}
where $g_i^0\equiv g_i(\mathbf R)$ at $R_\alpha=K_\alpha$, $\gamma\equiv V^{\mathrm{max}}\xi_E/D$, and $f'_{i\alpha},f''_{i\alpha}$ are the first and second Monod derivatives at $K_\alpha$. Equation~\eqref{eq:effhoi-Xder} is used for pairwise distinct $i,j,k$. For $k=i$, the first term carries a factor 2, and for $k=j$ a detoxification term appears; hence these repeated-index cases lie outside the distinct-species projection. The detoxifying species $k$ also depletes producer $i$'s resources; at second order only $h'(0)=V^{\mathrm{max}}/K^E$ enters, because the term involving $h''(0)$ is proportional to $E_{ijk}T_{ij}^2=O(\|C\|^3)$.

\paragraph*{Second derivative.}
Let $L_j=\ln I_j$, so $\mathcal F_j=g_je^{-L_j}-m_j-D$. Direct differentiation at $C=0$ gives
\begin{equation}
\frac{\partial^2\mathcal F_j}{\partial C_i\partial C_k}
=\frac{\partial^2g_j}{\partial C_i\partial C_k}
-\frac{\partial g_j}{\partial C_i}\frac{\partial L_j}{\partial C_k}
-\frac{\partial g_j}{\partial C_k}\frac{\partial L_j}{\partial C_i}
-g_j^0\frac{\partial^2L_j}{\partial C_i\partial C_k}
+g_j^0\frac{\partial L_j}{\partial C_i}\frac{\partial L_j}{\partial C_k},
\label{eq:effhoi-Gder}
\end{equation}
with
\begin{equation}
\frac{\partial^2g_j}{\partial C_i\partial C_k}
=\sum_\alpha\phi_{j\alpha}\Bigl[f''_{j\alpha}(K_\alpha)\frac{\partial R_\alpha}{\partial C_i}\frac{\partial R_\alpha}{\partial C_k}
+f'_{j\alpha}(K_\alpha)\frac{\partial^2R_\alpha}{\partial C_i\partial C_k}\Bigr],
\qquad
\frac{\partial g_j}{\partial C_i}=\sum_\alpha\phi_{j\alpha}f'_{j\alpha}(K_\alpha)\frac{\partial R_\alpha}{\partial C_i},
\label{eq:effhoi-gder}
\end{equation}
and
\begin{equation}
\frac{\partial L_j}{\partial C_i}=\frac{1}{K^{T}_{ij}}\frac{\partial T_{ij}}{\partial C_i},
\qquad
\frac{\partial^2L_j}{\partial C_i\partial C_k}
=\frac{1}{K^{T}_{ij}}\frac{\partial^2T_{ij}}{\partial C_i\partial C_k}
+\frac{1}{K^{T}_{kj}}\frac{\partial^2T_{kj}}{\partial C_i\partial C_k},
\label{eq:effhoi-Lder}
\end{equation}
all derivatives are evaluated at $C=0$ ($T_{mj}=0$, $(1+T_{mj}/K^T_{mj})^{-1}=1$). Each edge carries its own toxin derivative, and both incoming edges $i\to j$ and $k\to j$ contribute because $L_j$ sums over $i\ne j$. For pairwise distinct $i,j,k$, the quadratic log terms $(\partial T_{mj}/\partial C_i)(\partial T_{mj}/\partial C_k)/[(K^T_{mj})^2]$ vanish at $C=0$: because $E_{m\ell j}=0$ and $h(0)=0$, $T_{mj}$ depends to first order only on $C_m$, and for $i\ne k$ at most one of the two derivatives is nonzero.

\paragraph*{Coefficients.}
Substituting Eqs.~\eqref{eq:effhoi-Rder}--\eqref{eq:effhoi-Lder} gives
\begin{equation}
\boxed{
B_{ji}=\sum_\alpha\frac{1}{D}\frac{\phi_{j\alpha}\phi_{i\alpha}}{w_{i\alpha}}f'_{j\alpha}(K_\alpha)f_{i\alpha}(K_\alpha)
+\frac{\xi_T}{D\,K^{T}_{ij}}g_j^0g_i^0 \quad (i\ne j).
}
\label{eq:effhoi-B}
\end{equation}
For $i=j$, no self-toxin edge exists, so
\begin{equation}
B_{jj}=\sum_\alpha\frac{1}{D}\frac{\phi_{j\alpha}^2}{w_{j\alpha}}f'_{j\alpha}(K_\alpha)f_{j\alpha}(K_\alpha).
\label{eq:effhoi-Bjj}
\end{equation}
For distinct $i,j,k$,
\begin{equation}
\boxed{
\begin{aligned}
2Q_{jik}=\frac{\partial^2\mathcal F_j}{\partial C_i\partial C_k}
={}&\frac{\partial^2g_j}{\partial C_i\partial C_k}
-\frac{\partial g_j}{\partial C_i}\frac{1}{K^{T}_{kj}}\frac{\partial T_{kj}}{\partial C_k}
-\frac{\partial g_j}{\partial C_k}\frac{1}{K^{T}_{ij}}\frac{\partial T_{ij}}{\partial C_i}\\[2pt]
&-g_j^0\Bigl[\frac{1}{K^{T}_{ij}}\frac{\partial^2T_{ij}}{\partial C_i\partial C_k}
+\frac{1}{K^{T}_{kj}}\frac{\partial^2T_{kj}}{\partial C_i\partial C_k}\Bigr]
+\frac{g_j^0}{K^{T}_{ij}K^{T}_{kj}}\frac{\partial T_{ij}}{\partial C_i}\frac{\partial T_{kj}}{\partial C_k},
\end{aligned}
}
\label{eq:effhoi-Qclosed}
\end{equation}
where $f''_{i\alpha}(K_\alpha)=-2\mu^{\max}_iK^{M}_{i\alpha}/(K^{M}_{i\alpha}+K_\alpha)^3$. As a numerical check, $B_{ji}$ and $2Q_{jik}$ matched finite differences of the exact reduced growth in three- and four-consumer systems with uniform parameters, per-edge $K^T$, per-pair $K^M,w$, and random Bernoulli topologies (thirty-seven distinct triples).

\paragraph*{Ordered split.}
In Eq.~\eqref{eq:effhoi-target}, we assign each term of Eq.~\eqref{eq:effhoi-Qclosed} to its producing edge. The resource terms and the product $(\partial T_{ij}/\partial C_i)(\partial T_{kj}/\partial C_k)/(K^T_{ij}K^T_{kj})$ are shared equally between the two ordered coefficients. The terms containing $\partial T_{ij}/\partial C_i$ and $\partial^2T_{ij}/\partial C_i\partial C_k$ belong to edge $i\to j$. This gives
\begin{equation}
\boxed{
\begin{aligned}
H_{jik}={}&\tfrac12\frac{\partial^2g_j}{\partial C_i\partial C_k}
-\frac{1}{K^{T}_{ij}}\frac{\partial g_j}{\partial C_k}\frac{\partial T_{ij}}{\partial C_i}
-\frac{g_j^0}{K^{T}_{ij}}\frac{\partial^2T_{ij}}{\partial C_i\partial C_k}\\
&+\tfrac12\frac{g_j^0}{K^{T}_{ij}K^{T}_{kj}}\frac{\partial T_{ij}}{\partial C_i}\frac{\partial T_{kj}}{\partial C_k}.
\end{aligned}
}
\label{eq:effhoi-H}
\end{equation}
For distinct $i,j,k$, the coefficient $H_{jki}$ follows by exchanging $i\leftrightarrow k$, and
\begin{equation}
H_{jik}+H_{jki}=2Q_{jik}.
\label{eq:effhoi-Hsum}
\end{equation}
Thus Eq.~\eqref{eq:effhoi-target} is invariant under antisymmetric redistribution; Eq.~\eqref{eq:effhoi-H} is one convenient assignment, and only the sum in Eq.~\eqref{eq:effhoi-Hsum} is fixed by the reduced dynamics.

\paragraph*{Symmetric pair.}
The coefficient of the unordered monomial in the ordered sum of Eq.~\eqref{eq:effhoi-target} is
\begin{equation}
H^{\mathrm{sym}}_{jik}\equiv H_{jik}+H_{jki}=2Q_{jik}.
\label{eq:effhoi-Hsym}
\end{equation}
Using Eq.~\eqref{eq:effhoi-H} and the $\gamma$ dependence of $\partial^2T_{ij}/\partial C_i\partial C_k$ in Eq.~\eqref{eq:effhoi-Xder}, we obtain
\begin{equation}
\begin{aligned}
\Delta H^{\mathrm{sym}}_{jik}
&\equiv\left[H^{\mathrm{sym}}_{jik}\right]_\gamma-\left[H^{\mathrm{sym}}_{jik}\right]_{\gamma=0}
=\frac{\gamma}{K^E}\frac{g_i^0g_j^0g_k^0}{D}
\left(\tau_{ij}+\tau_{kj}\right)\ge0,
\end{aligned}
\label{eq:effhoi-DHsym}
\end{equation}
where $\tau_{ab}=0$ for an absent edge in the imposed hierarchy. The increment is strictly positive when at least one of the edges $i\to j$ and $k\to j$ exists and all remaining multiplicative factors are positive; it vanishes for the top-ranked consumer, which has no incoming toxin edge.

\paragraph*{Scope.}
Equation~\eqref{eq:effhoi-target} combines second-order truncation with distinct-species projection. Repeated-index quadratic terms are omitted by the projection; they are generally of the same $O(C^2)$ order as the retained terms and are not assumed negligible. The dynamical interpretation uses the quasi-steady branch; the Taylor coefficients are exact derivatives of the reduced field at $C=0$.

\section{Equilibrium dynamical-mean-field description of the abundance distribution}
\label{sec:dmft_sad}

\paragraph*{Target and closure.}
The target is Eq.~\eqref{eq:dmft-full-P}, the empirical mixture over $S_C$ strains of $P(C\,|\,q_i)$, where $q_i\equiv\mu^{\max}_i$ and $n_i$ is the number of incoming toxin edges. For the static closure, time-dependent kernels are replaced by static susceptibilities~\cite{2019_JPhysA_RoyBiroliBuninCammarota}. We assume a locally stable stationary state on the branch of interest; multiple locally stable states are not resolved. Traits, losses, yields, preferred resources, incoming $K^{T}_{ki}$, and the edge set are quenched; we take $m_i=m$ and a common $D$ unless stated otherwise. Only the fluctuating inhibitory field is averaged~\cite{SI_2017_PRE_Bunin,2017_PRL_TikhonovMonasson,2019_JPhysA_RoyBiroliBuninCammarota}; the realized community is retained.

\paragraph*{QSSA balances.}
We use the notation of Eqs.~\eqref{eq:dmft-notation} and \eqref{eq:dmft-inhibition}: $g_i,f_{i\alpha},f'_{i\alpha}$ and $I_i,L_i,\ell_{ki}$, with $T_{ki}$ the toxin from $k$ to $i$. Self-inhibition is excluded.
\begin{equation}
g_i(\mathbf R)=\sum_\alpha\phi_{i\alpha}f_{i\alpha}(R_\alpha),
\qquad
f_{i\alpha}(R_\alpha)=\frac{\mu^{\max}_iR_\alpha}{K^{M}_{i\alpha}+R_\alpha},
\qquad
f'_{i\alpha}\equiv\frac{\partial f_{i\alpha}}{\partial R_\alpha}
=\frac{\mu^{\max}_iK^{M}_{i\alpha}}{(K^{M}_{i\alpha}+R_\alpha)^2}.
\label{eq:dmft-notation}
\end{equation}
\begin{equation}
I_i=\prod_{k\neq i}\left(1+\frac{T_{ki}}{K^{T}_{ki}}\right),
\qquad
L_i\equiv\ln I_i=\sum_{k\neq i}\ell_{ki},
\qquad
\ell_{ki}\equiv\ln\left(1+\frac{T_{ki}}{K^{T}_{ki}}\right).
\label{eq:dmft-inhibition}
\end{equation}
For the detoxifier $E_{kij}$ ($j\ne k,i$), the stationary balance $\dot E_{kij}=\xi_E C_jg_j-DE_{kij}$ gives Eq.~\eqref{eq:dmft-Theta}:
\begin{equation}
E_{kij}=\Theta\,C_jg_j,
\qquad
\Theta\equiv\frac{\xi_E}{D}.
\label{eq:dmft-Theta}
\end{equation}
The toxin balance is
\begin{equation}
D\,T_{ki}+\left(\Theta\sum_{j\neq k,i}C_jg_j\right)\frac{V^{\mathrm{max}}T_{ki}}{K^{E}+T_{ki}}=\xi_TC_kg_k .
\label{eq:dmft-toxin}
\end{equation}
With $P_{ki}\equiv\xi_TC_kg_k\ge0$ and $S^{E}_{ki}\equiv\Theta\sum_{j\neq k,i}C_jg_j\ge0$, the toxin balance becomes Eq.~\eqref{eq:dmft-toxin-quadratic}:
\begin{equation}
D\,T_{ki}^2+\left(D\,K^{E}+V^{\mathrm{max}}S^{E}_{ki}-P_{ki}\right)T_{ki}-P_{ki}K^{E}=0.
\label{eq:dmft-toxin-quadratic}
\end{equation}
At $T_{ki}=0$, the left-hand side equals $-P_{ki}K^{E}\le0$, and it tends to $+\infty$ as $T_{ki}\to\infty$. Hence the quadratic has a unique non-negative root, Eq.~\eqref{eq:dmft-toxin-root}:
\begin{equation}
T_{ki}(C)=
\frac{P_{ki}-D K^{E}-V^{\mathrm{max}}S^{E}_{ki}
+\sqrt{\left(D K^{E}+V^{\mathrm{max}}S^{E}_{ki}-P_{ki}\right)^2+4DP_{ki}K^{E}}}{2D}.
\label{eq:dmft-toxin-root}
\end{equation}
The resource concentration is the unique root in $(0,K_\alpha)$ of Eq.~\eqref{eq:dmft-resource}: the left-hand side decreases and the right-hand side increases with $R_\alpha$.
\begin{equation}
D\left(K_\alpha-R_\alpha\right)=\sum_i\phi_{i\alpha}C_i\frac{f_{i\alpha}(R_\alpha)}{w_{i\alpha}}.
\label{eq:dmft-resource}
\end{equation}
The stationarity conditions are Eqs.~\eqref{eq:dmft-equilibrium-positive} and \eqref{eq:dmft-equilibrium-extinct}:
\begin{equation}
C_i>0\ \Longrightarrow\ g_i=(m_i+D)I_i,
\label{eq:dmft-equilibrium-positive}
\end{equation}
\begin{equation}
C_i=0\ \Longrightarrow\ g_i\le(m_i+D)I_i.
\label{eq:dmft-equilibrium-extinct}
\end{equation}
The total loss rate $m_i+D$ enters this stationarity condition.

\paragraph*{Cavity response.}
For fixed $\{C_i\}$, Eqs.~\eqref{eq:dmft-resource} and \eqref{eq:dmft-toxin-quadratic} give $g_i$ and $\ell_{ki}$. The response equation is
\begin{equation}
\lambda_i\equiv-\frac{\partial g_i}{\partial C_i}.
\label{eq:dmft-lambda-def}
\end{equation}
With $\partial\dot R_\alpha/\partial R_\alpha=-D-\sum_jC_j\phi_{j\alpha}f'_{j\alpha}/w_{j\alpha}$ and $\partial\dot R_\alpha/\partial C_i=-\phi_{i\alpha}f_{i\alpha}/w_{i\alpha}$, implicit differentiation of the resource balance at fixed toxin gives Eq.~\eqref{eq:dmft-dR-dC}:
\begin{equation}
\frac{\partial R_\alpha}{\partial C_i}
=-\frac{\phi_{i\alpha}f_{i\alpha}(R^{*}_\alpha)/w_{i\alpha}}
{D+\sum_jC_j\phi_{j\alpha}f'_{j\alpha}(R^{*}_\alpha)/w_{j\alpha}}.
\label{eq:dmft-dR-dC}
\end{equation}
Substituting this into $-\partial g_i/\partial C_i=-\sum_\alpha\phi_{i\alpha}f'_{i\alpha}\partial R_\alpha/\partial C_i$ gives Eq.~\eqref{eq:dmft-lambda}:
\begin{equation}
\lambda_i
=\sum_\alpha
\frac{\phi_{i\alpha}^2\,f_{i\alpha}(R^{*}_\alpha)\,f'_{i\alpha}(R^{*}_\alpha)}
{w_{i\alpha}\left[D+\sum_jC_j\phi_{j\alpha}f'_{j\alpha}(R^{*}_\alpha)/w_{j\alpha}\right]}
>0.
\label{eq:dmft-lambda}
\end{equation}
The right-hand side is positive because $f_{i\alpha},f'_{i\alpha}>0$ and the denominator is positive. The cavity field is
\begin{equation}
b_i\equiv g_i(C)+\lambda_iC_i.
\label{eq:dmft-b}
\end{equation}
The frozen-environment Taylor expansion is
\begin{equation}
g_i(C_i')=g_i(C)+\frac{\partial g_i}{\partial C_i}(C_i'-C)+O((C_i'-C)^2)
=b_i-\lambda_iC_i'+O((C_i'-C)^2).
\label{eq:dmft-cavity}
\end{equation}
At fixed consumer abundances, Eqs.~\eqref{eq:dmft-resource}, \eqref{eq:dmft-toxin-quadratic}, and \eqref{eq:dmft-lambda} are exact. The error in Eq.~\eqref{eq:dmft-cavity} is set by the curvature of $g_i$ and is zero when $g_i$ is linear.

\paragraph*{Single-strain map.}
The toxin edges $k\to i$ have $k\ne i$, and the detoxifiers exclude $j=i$; hence
\begin{equation}
\frac{\partial L_i}{\partial C_i}\Big|_{\mathrm{fixed}\ \mathbf R,\mathbf T}=0.
\label{eq:dmft-L-independent}
\end{equation}
Any residual dependence of $L_i$ on $C_i$ through the shared QSS states is a frozen-environment error, which is closed below. For a surviving strain, combining Eqs.~\eqref{eq:dmft-equilibrium-positive} and \eqref{eq:dmft-cavity} gives Eq.~\eqref{eq:dmft-single-species}:
\begin{equation}
C_i=\frac{1}{\lambda_i}\max\left\{b_i-(m_i+D)\,\exp(L_i),\,0\right\}.
\label{eq:dmft-single-species}
\end{equation}
A nonpositive value of the first argument corresponds exactly to extinction, Eq.~\eqref{eq:dmft-equilibrium-extinct}.

\paragraph*{Inhibition law.}
In Eq.~\eqref{eq:dmft-single-species}, only $L_i$ is treated as random. Conditional on $q_i$, $n_i$, and the empirical distribution of the incoming $\ell_{ki}$, we use Eq.~\eqref{eq:dmft-L-gaussian}, with $\bar\ell_i=\bar L_i/n_i$:
\begin{equation}
L_i\,|\,q_i\sim\mathcal N\!\left(\bar L_i,\sigma_{L_i}^2\right),
\qquad
\bar L_i\equiv\sum_{k\neq i}\ell_{ki},
\qquad
\sigma_{L_i}^2\equiv\sum_{k\neq i}\left(\ell_{ki}-\bar\ell_i\right)^2.
\label{eq:dmft-L-gaussian}
\end{equation}
The mean is the realized mean, and the variance is that of an independently resampled sum. Only the link-resampling average is taken: the traits and the realized topology are quenched, and the Gaussian law applies to resampled edges, not to a fixed network. It is justified by the central limit theorem for large $n_i$ and is a moment-matched surrogate otherwise; the variance is zero for $n_i\le1$.

\paragraph*{Survival and abundance law.}
For $\sigma_{L_i}=0$, $s_i=\mathbf 1_{\bar L_i<L_i^c}$ and the per-strain law is deterministic, $\delta(C-C_i)$; on the surviving branch $\rho_i\to\delta(C-C_i)$, with first and second moments $m_{C,i}=C_i$ and $q_{C,i}=C_i^2$. Equation~\eqref{eq:dmft-deterministic} gives
\begin{equation}
C_i=\frac{1}{\lambda_i}\max\left\{b_i-(m_i+D)e^{\bar L_i},\,0\right\}.
\label{eq:dmft-deterministic}
\end{equation}
This is exact for the reduced equilibrium map and is used for $n_i\le1$. For $\sigma_{L_i}>0$, define $L_i^c\equiv\ln[b_i/(m_i+D)]$. Then Eq.~\eqref{eq:dmft-survival} gives
\begin{equation}
s_i=\Pr(L_i<L_i^c)
=\frac12\left[1+\mathrm{erf}\!\left(\frac{L_i^c-\bar L_i}{\sqrt{2}\,\sigma_{L_i}}\right)\right],
\qquad
\mathrm{erf}(x)\equiv\frac{2}{\sqrt{\pi}}\int_0^xe^{-t^2}\,\mathrm dt.
\label{eq:dmft-survival}
\end{equation}
Equation~\eqref{eq:dmft-changevar} gives
\begin{equation}
L=\ln\frac{b_i-\lambda_iC}{m_i+D},
\qquad
\frac{\mathrm dL}{\mathrm dC}=-\frac{\lambda_i}{b_i-\lambda_iC}.
\label{eq:dmft-changevar}
\end{equation}
Hence Eq.~\eqref{eq:dmft-positive-density} gives
\begin{equation}
\rho_i(C)=\frac{\lambda_i}{s_i\,\sigma_{L_i}\,[b_i-\lambda_iC]}\,
\frac{1}{\sqrt{2\pi}}\,
\exp\!\left[-\frac12\left(
\frac{\ln\!\left(\frac{b_i-\lambda_iC}{m_i+D}\right)-\bar L_i}{\sigma_{L_i}}
\right)^2\right],
\qquad 0<C<\frac{b_i}{\lambda_i}.
\label{eq:dmft-positive-density}
\end{equation}
This distribution is not lognormal: $C$ is affine in $e^L$ up to the positive-part truncation, so $\rho_i$ terminates at $C=b_i/\lambda_i$ and has no power-law tail. As $L$ ranges over $L<L_i^c$, $C$ ranges over $(0,b_i/\lambda_i)$, so $\int_0^{b_i/\lambda_i}\rho_i\,dC=1$. The per-strain and community laws are Eqs.~\eqref{eq:dmft-conditional-P} and \eqref{eq:dmft-full-P}, with $\bar s\equiv S_C^{-1}\sum_i s_i$:
\begin{align}
P(C\,|\,q_i)&=
\begin{cases}
1-s_i, & C=0,\\[4pt]
s_i\,\rho_i(C), & C>0,
\end{cases}
\label{eq:dmft-conditional-P}\\
P(C)&=
\begin{cases}
1-\bar s, & C=0,\\[4pt]
\displaystyle\frac1{S_C}\sum_{i=1}^{S_C}s_i\,\rho_i(C), & C>0,
\end{cases}
\qquad
\bar s\equiv\frac1{S_C}\sum_{i=1}^{S_C}s_i.
\label{eq:dmft-full-P}
\end{align}

\paragraph*{Moments.}
On the surviving region $L<L_i^c$, $C=[b_i-(m_i+D)e^L]/\lambda_i$. With $z_i\equiv(L_i^c-\bar L_i)/\sigma_{L_i}$, the moments are given by Eqs.~\eqref{eq:dmft-mC} and \eqref{eq:dmft-qC}:
\begin{equation}
m_{C,i}=\frac{1}{\lambda_i}\left[b_i s_i-(m_i+D)\,e^{\bar L_i+\sigma_{L_i}^2/2}\,
\frac12\left(1+\mathrm{erf}\frac{z_i-\sigma_{L_i}}{\sqrt2}\right)\right],
\label{eq:dmft-mC}
\end{equation}
\begin{equation}
\begin{aligned}
q_{C,i}={}&\frac{1}{\lambda_i^2}\Big[b_i^2s_i
-2b_i(m_i+D)e^{\bar L_i+\sigma_{L_i}^2/2}\,
\frac12\left(1+\mathrm{erf}\frac{z_i-\sigma_{L_i}}{\sqrt2}\right)\\
&+(m_i+D)^2e^{2\bar L_i+2\sigma_{L_i}^2}\,
\frac12\left(1+\mathrm{erf}\frac{z_i-2\sigma_{L_i}}{\sqrt2}\right)\Big].
\end{aligned}
\label{eq:dmft-qC}
\end{equation}
These are unconditional moments including the $C=0$ atom; the conditional survivor mean is $m_{C,i}/s_i$. The mean $m_{C,i}$ enters the self-consistency condition, while $q_{C,i}$ is a distributional output. For $\sigma_{L_i}\to0$, they reduce to $m_{C,i}=C_i$ and $q_{C,i}=C_i^2$ (Eq.~\eqref{eq:dmft-deterministic}).

\paragraph*{Self-consistent closure.}
The self-consistency condition is $C_i=m_{C,i}$ for all strains. Given $\{C_i\}$, solve Eqs.~\eqref{eq:dmft-resource} and \eqref{eq:dmft-toxin-quadratic}, compute $\lambda_i,b_i$, obtain $\bar L_i,\sigma_{L_i}$ from Eq.~\eqref{eq:dmft-L-gaussian}, and update $C_i$ from Eq.~\eqref{eq:dmft-mC}. Iterate until $\max_i|C_i^{\mathrm{new}}-C_i|/\max_jC_j<\epsilon$, using damping and a positive floor on $C_i$. For $\sigma_{L_i}=0$, this gives the deterministic equilibrium map; for $\sigma_{L_i}>0$, it gives the mean-field state of the resampled-edge ensemble.

\paragraph*{Numerical check.}
As a full-ODE check, we use a three-species community with measured isolate growth rates and homogeneous interaction parameters from the Figs.~1--2 set ($K^{T}=10$ mg L$^{-1}$, $V^{\mathrm{max}}=100.6$ h$^{-1}$). The closure reproduces the full-ODE values $C_i=22.16$, $52.44$, $52.82$ mg L$^{-1}$ as $22.23$, $52.55$, $52.56$ mg L$^{-1}$, and the relative abundances $0.1739$, $0.4115$, $0.4145$ as $0.1746$, $0.4127$, $0.4128$ (Bray--Curtis dissimilarity $0.0018$). For two of the three strains, $n_i\le1$: the deterministic branch applies, and only the third uses the Gaussian law. The residual is the $O(\sigma_{L_i}^2)$ difference between the truncated-law mean and the mean-field value; this test checks the implementation and closure algebra, not the Gaussian shape.

\paragraph*{Limits.}
(i) Deterministic inhibition: for $\sigma_{L_i}=0$, Eq.~\eqref{eq:dmft-single-species} is exact and the mixture consists of atoms at $C_i=\frac{1}{\lambda_i}\max\left\{b_i-(m_i+D)e^{\bar L_i},\,0\right\}$. (ii) Symmetric community: identical traits, allocations, and losses give relabelling symmetry, hence $C_i=C$ and the single-strain law applies. (iii) Unsaturated toxin, exchangeable ensemble: for $T_{ki}\ll K^{E}$, Eq.~\eqref{eq:dmft-unsaturated} applies:
\begin{equation}
T_{ki}\simeq\frac{P_{ki}}{\Delta^{\mathrm{eff}}_{ki}},
\qquad
\Delta^{\mathrm{eff}}_{ki}\equiv D+\frac{V^{\mathrm{max}}}{K^{E}}\Theta\sum_{j\neq k,i}C_jg_j,
\qquad
\ell_{ki}\simeq\frac{\xi_TC_kg_k}{K^{T}_{ki}\Delta^{\mathrm{eff}}_{ki}}.
\label{eq:dmft-unsaturated}
\end{equation}
The toxin approximation uses $h(T_{ki})\simeq V^{\mathrm{max}}T_{ki}/K^{E}$ for unsaturated detoxification, $T_{ki}\ll K^{E}$. The last relation is the expansion $\ln(1+T_{ki}/K^{T}_{ki})\simeq T_{ki}/K^{T}_{ki}$ of the logarithmic inhibition $\ell_{ki}$; it additionally requires $T_{ki}\ll K^{T}_{ki}$. For an exchangeable dense ensemble with connectances $p_T,p_{\mathrm{HOI}}$, mean detoxifier-production flux $m_\phi>0$ per strain, $L$ with mean $\mu_L$ and standard deviation $\sigma_L$, and common $K^{T}$, Eq.~\eqref{eq:dmft-dense-limit} gives
\begin{equation}
\Delta^{\mathrm{eff}}\to D+\frac{V^{\mathrm{max}}}{K^{E}}\Theta\,p_{\mathrm{HOI}}S_Cm_\phi,
\qquad
\mu_L\to\frac{p_T\,\xi_TK^{E}}{K^{T}V^{\mathrm{max}}\Theta\,p_{\mathrm{HOI}}},
\qquad
\sigma_L=O(S_C^{-1/2}).
\label{eq:dmft-dense-limit}
\end{equation}
The first relation follows from the extensive sum in $\Delta^{\mathrm{eff}}$; $m_\phi$ cancels in $\mu_L$; and $\sigma_L=O(S_C^{-1/2})$. The single-strain law reduces to an exchangeable truncated-Gaussian closed form when this limit is ensemble-averaged over a Gaussian resource-uptake field in the resource supply $K_\alpha$, with $K_\alpha$ sampled within its reported range. This is not a limit of the finite-community closure, which keeps the realized resource and toxin QSS states. (iv) Sparse in-degree: for $n_i=O(1)$ or broad increments, the sum is a compound-Poisson marked sum; we use a moment-matched Gaussian surrogate.

\paragraph*{Assumptions and scope.}
(A1) A locally stable stationary state exists on the branch of interest; near an instability, or when more than one locally stable state exists, the static closure may fail to represent the long-time state. (A2) The growth response is linear over the focal range (Eq.~\eqref{eq:dmft-cavity}). It is exact for linear $g_i$, and this approximation is the main finite-abundance error. (A3) $L_i$ is Gaussian conditional on $n_i$ and the incoming log-increments (Eq.~\eqref{eq:dmft-L-gaussian}); this is justified by the central limit theorem for large in-degree and is a moment-matched surrogate otherwise. (A4) Self-consistency is imposed on the mean; cross-strain inhibition correlations beyond shared QSS states are neglected. (A5) There is a unique non-negative toxin root (Eq.~\eqref{eq:dmft-toxin-root}), a unique resource root (Eq.~\eqref{eq:dmft-resource}), and positive logarithm arguments.

The closure is a finite-community closure at the observed community size, not an $S_C\to\infty$ theorem. Its accuracy improves with in-degree and for small $\sigma_{L_i}$, and degrades in the sparse-toxin regime. Exponential tails are not addressed: positive-part truncation gives a continuous part with a finite upper edge and no power-law tail.

\section{Notation, units, and calibration}
\label{sec:params}\label{sec:values}
Table~\ref{tab:symbols} lists the symbols used here and in the main text; Table~\ref{tab:param-ranges} gives the literature-reported consumer-resource, toxin, and detoxification parameters. Protocol-derived resource inventories are described below; adopted simulation values are listed in Sec.~\ref{sec:demo-params}.

\begingroup
\renewcommand{\arraystretch}{1.30}
\begin{longtable}{@{}>{\raggedright\arraybackslash}p{0.30\textwidth}>{\raggedright\arraybackslash}p{0.64\textwidth}@{}}
\caption{\label{tab:symbols}Symbols used in the main text and in Supplemental Material.}\\
\hline
Symbol & Definition\\
\hline
\endfirsthead
\hline
Symbol & Definition\\
\hline
\endhead
\hline
\endfoot
$S_C$ & number of consumer species\\
\rowcolor[gray]{0.94}$S_R$ & number of distinct resources\\
$C_i$ & abundance of consumer $i$ (mg dry weight per L)\\
\rowcolor[gray]{0.94}$R_\alpha$ & abundance of resource $\alpha$ ($\mu$mol C L$^{-1}$)\\
$T_{ki}$ & toxin produced by consumer $k$ and acting on consumer $i$ (mg L$^{-1}$)\\
\rowcolor[gray]{0.94}$E_{kij}$ & detoxifier enzyme produced by species $j$ that degrades $T_{ki}$ (mg L$^{-1}$)\\
$f_{i\alpha}(R_\alpha)$ & growth rate on single resource, $f_{i\alpha}(R_\alpha)=\mu^{\max}_iR_\alpha/(K^{M}_{i\alpha}+R_\alpha)$ \\
\rowcolor[gray]{0.94}$g_i$ & growth rate on mixed carbon sources, $g_i=\sum_\alpha\phi_{i\alpha}f_{i\alpha}(R_\alpha)$\\
$\mu^{\max}_i$ & maximal growth rate of consumer $i$ \\
\rowcolor[gray]{0.94}$K^{M}$ & Monod constant\\
$w_{i\alpha}$ & dry weight yield of consumer $i$ on resource $\alpha$\\
\rowcolor[gray]{0.94}$\phi_{i\alpha}$ ($\Delta_i \equiv \phi_{ii}$) & proteome allocation $\sum_\alpha\phi_{i\alpha}=1$; resource preference\\
$K_\alpha$ & carrying capacity of resource $\alpha$\\
\rowcolor[gray]{0.94}$m_i$ & death rate of consumer $i$\\
$D$ & dilution rate\\
\rowcolor[gray]{0.94}$\xi_T$, $\xi_E$ & toxin and detoxifier production yields\\
$K^{T}_{ki}$ & half-inhibitory toxin concentration\\
\rowcolor[gray]{0.94}$\tau_{ki}\equiv \xi_T/(K^{T}_{ki}D)$ & effective toxin strength\\
$K^{E}$, $V^{\mathrm{max}}$ & Michaelis constant and the maximal rate of the detoxifying enzyme\\
\rowcolor[gray]{0.94}$\lambda_{ki}$ & invasion eigenvalue of species $i$ at the species-$k$ exclusion equilibrium\\
$\kappa_j$, $B_{ji}$, $H_{jik}$ & the classical HOI coefficients in Sec.~\ref{sec:effhoi}\\
\rowcolor[gray]{0.94}$s_i$ & survival probability of strain $i$ (Sec.~\ref{sec:dmft_sad})\\
$\rho_i(C)$ & normalized density of positive abundance (Sec.~\ref{sec:dmft_sad})\\
\rowcolor[gray]{0.94}$\bar s\equiv S_C^{-1}\sum_{i=1}^{S_C}s_i$ & mean survival probability\\
$\gamma\equiv V^{\max}\xi_E/D$ & dimensionless HOI strength\\
\rowcolor[gray]{0.94}$I_i\equiv \prod_{k\neq i}(1+T_{ki}/K^{T}_{ki})$ & inhibition factor\\
$L_i$ & log-inhibition of strain $i$\\
\rowcolor[gray]{0.94}$L_i^c\equiv\ln[b_i/(m_i+D)]$ & critical log-inhibition threshold for strain $i$\\
$\sigma_{L_i}$ & standard deviation of the Gaussian log-inhibition of strain $i$\\
\rowcolor[gray]{0.94}$P(C)$ & abundance distribution of the DMFT\\
\end{longtable}
\endgroup

\begin{table}[h]
\centering
\small
\setlength{\tabcolsep}{4pt}
\renewcommand{\arraystretch}{1.25}
\caption{\label{tab:param-ranges}Literature-reported parameter values.}
\begin{tabular}{@{}>{\raggedright\arraybackslash}p{0.12\textwidth}>{\raggedright\arraybackslash}p{0.27\textwidth}>{\raggedright\arraybackslash}p{0.33\textwidth}>{\raggedright\arraybackslash}p{0.22\textwidth}@{}}
\hline
Parameter & System & Reported range & Unit \\
\hline
$m_i$ & \emph{E.~coli} and aquatic bacterial assemblages & $0.01$--$0.03$~\cite{1985_AEM_ServaisMortality,2019_CellSyst_Schink,2020_MolSystBiol_Biselli};\newline $4.6$--$33.9\times10^{-3}$ (overall)~\cite{2003_WaterRes_Menon} & h$^{-1}$\\
\arrayrulecolor[gray]{0.5}\hline\arrayrulecolor[gray]{0}
\multirow{3}{*}{$K^{M}$} & \cellcolor[gray]{0.94}\emph{S.~marcescens} & \cellcolor[gray]{0.94}$4.7\times10^{1}$~\cite{1993_JIndMicrobiol_Henriette} & \cellcolor[gray]{0.94}$\mu$mol C L$^{-1}$\\
 & \cellcolor[gray]{0.94}\emph{Pseudomonas} & \cellcolor[gray]{0.94}$6.3\times10^{2}$--$1.08\times10^{3}$~\cite{2023_PNAS_Fink} & \cellcolor[gray]{0.94}$\mu$mol C L$^{-1}$\\
 & \cellcolor[gray]{0.94}\emph{E.~coli}, \emph{Klebsiella} & \cellcolor[gray]{0.94}$1.3\times10^{2}$--$3.3\times10^{2}$~\cite{2011_Springer_VilladsenBioreaction} & \cellcolor[gray]{0.94}$\mu$mol C L$^{-1}$\\
\arrayrulecolor[gray]{0.5}\hline\arrayrulecolor[gray]{0}
$w$ & \emph{P.~putida} & $0.0117$--$0.0119$~\cite{2013_BMCBiotechnol_vanDuuren} & mg DW ($\mu$mol C)$^{-1}$\\
\arrayrulecolor[gray]{0.5}\hline\arrayrulecolor[gray]{0}
\multirow{5}{*}{$K^{T}$} & \cellcolor[gray]{0.94}Klebicins & \cellcolor[gray]{0.94}$0.1$--$0.8$~\cite{2019_SciRep_Denkovskiene} & \cellcolor[gray]{0.94}$\mu$g mL$^{-1}$\\
 & \cellcolor[gray]{0.94}Enterocin E-760 & \cellcolor[gray]{0.94}$0.05$--$3.2$~\cite{2008_AAC_Line} & \cellcolor[gray]{0.94}$\mu$g mL$^{-1}$\\
 & \cellcolor[gray]{0.94}Microcin E492 & \cellcolor[gray]{0.94}$0.16$--$9.5$~\cite{2003_MolMicrobiol_DestoumieuxGarzon} & \cellcolor[gray]{0.94}$\mu$g mL$^{-1}$\\
 & \cellcolor[gray]{0.94}Pyocyanin & \cellcolor[gray]{0.94}$20$--$300$~\cite{2023_MicrobCellFact_Shouman} & \cellcolor[gray]{0.94}$\mu$g mL$^{-1}$\\
 & \cellcolor[gray]{0.94}Delftibactin A & \cellcolor[gray]{0.94}$8$--$64$~\cite{2019_FrontMicrobiol_TejmanYarden} & \cellcolor[gray]{0.94}$\mu$g mL$^{-1}$\\
\arrayrulecolor[gray]{0.5}\hline\arrayrulecolor[gray]{0}
\multirow{4}{*}{$\xi_T$} & \multirow{2}{*}{Pyocyanin} & low production: $5\times10^{-6}$~\cite{2020_Microorganisms_BacameValenzuela} & mg (mg DW)$^{-1}$\\
 & & high production: $2.9$--$3.1\times10^{-3}$~\cite{2020_Microorganisms_BacameValenzuela} & mg (mg DW)$^{-1}$\\
 & Pyocyanin & $0.0354$--$0.117$~\cite{2025_ApplMicrobiolBiotechnol_HonselmannPyocyanin} & mg (mg DW)$^{-1}$\\
 & Actinorhodin & $0.122$--$0.130$~\cite{2012_MicrobCellFact_SohoniStreptomyces} & mg (mg DW)$^{-1}$\\
\arrayrulecolor[gray]{0.5}\hline\arrayrulecolor[gray]{0}
\multirow{2}{*}{$V^{\mathrm{max}}$} & \cellcolor[gray]{0.94}AmpC $\beta$-lactamase & \cellcolor[gray]{0.94}$1.66$--$1.80\times10^{6}$~\cite{2005_AAC_Bauvois} & \cellcolor[gray]{0.94}h$^{-1}$\\
 & \cellcolor[gray]{0.94}PodA & \cellcolor[gray]{0.94}$4.32\pm0.25\times10^{3}$~\cite{2017_Science_CostaPodA} & \cellcolor[gray]{0.94}h$^{-1}$\\
\arrayrulecolor[gray]{0.5}\hline\arrayrulecolor[gray]{0}
\multirow{2}{*}{$K^{E}$} & AmpC $\beta$-lactamase & $7.9$--$15.1$~\cite{2005_AAC_Bauvois} & mg L$^{-1}$\\
 & PodA & $<210$~\cite{2017_Science_CostaPodA} & mg L$^{-1}$\\
\hline
\end{tabular}
\end{table}

\section{Parameters used in the main text}
\label{sec:demo-params}
The parameter sets used for Figs.~1-3 are given below; literature-based parameter ranges are given in Table~\ref{tab:param-ranges} where available.

\begin{figure}[htbp]
\centering
\includegraphics[width=\linewidth]{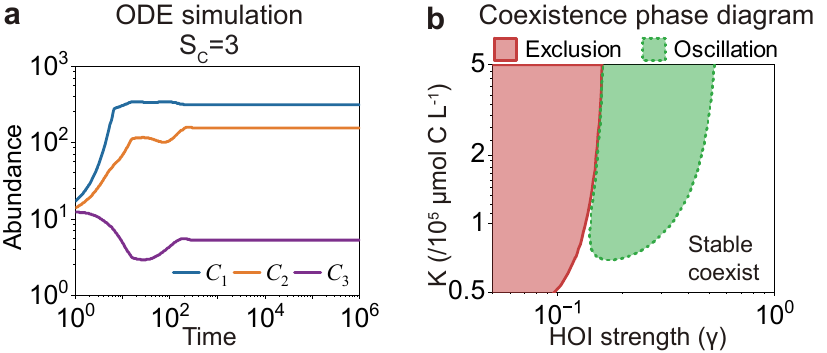}
\caption{Three-consumer coexistence and the coexistence regimes. (a) Simulated abundance trajectories for the three-consumer \textit{in vitro} community using the parameters fitted in Fig.~\ref{fig:community-abundance}(a) (Sec.~\ref{sec:demo-params}), with the observed pairwise exclusion hierarchy imposed; all three consumers persist and approach abundances matching the measured relative composition. (b) Phase diagram in HOI strength $\gamma$ and resource supply $K$, using the Fig.~\ref{fig:coexistence-threshold} parameter set (different from panel (a); Sec.~\ref{sec:demo-params}), with the strict transitive pairwise exclusion hierarchy imposed. The solid curve denotes the coexistence threshold $\gamma_c$; above it, coexistence is stable (white) or oscillatory (green). Red denotes exclusion only; the green shaded region, bounded by the dashed Hopf curve, marks oscillatory coexistence (limit cycle), which emerges as the resource supply increases.}
\label{fig:si-emergent-coexistence}
\end{figure}

\noindent\textbf{Figs.~1-2.} 
We use $S_C=S_R=3$ and three representative maximum growth rates, $\mu^{\max}=(0.45,0.66,0.77)$, and death rates $m=(0.023,\,0.018,\,0.021)$, within the reported range, respectively.
The resource preference is $\phi_{ii}=2/3$.
The remaining consumer-resource parameters are homogeneous:
$K^{M}=60$, $w=1.2\times10^{-2}$,
$D=0.10$, and $K=1.7\times10^{5}$ per pool, inside the range
$\sum_\alpha K_\alpha=5.0\times10^{5}$.
$K^{T}=75$, $\xi_T=0.12$,
$V^{\mathrm{max}}=5.0\times10^{2}$, and $\xi_E=1.0\times10^{-4}$, with
$K^{E}=10$ throughout (Figs.~1c, 1d and 2b--2d).
The value $V^{\mathrm{max}}=5.0\times10^{2}$ corresponds to $\gamma=0.50$.
For Fig.~1(c), $\gamma=0$. For Fig.~1(d), $\gamma=1.0$ ($V^{\mathrm{max}}=1.0\times10^{3}$, above the limit-cycle region, where coexistence is a stable node).
These parameters impose the strict transitive pairwise exclusion hierarchy $C_1\inh C_2\inh C_3$ (Sec.~\ref{sec:tauc}). The corresponding coexistence phase diagram in $(\gamma,K)$ is shown in Fig.~\ref{fig:si-emergent-coexistence}(b).

\begin{figure}[htbp]
\centering
\includegraphics[width=\linewidth]{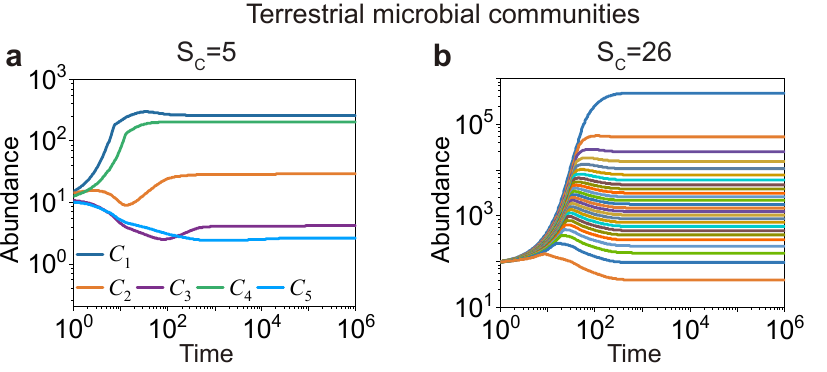}
\caption{Coexistence in five- and 26-taxon communities. (a) Simulated abundance trajectories for the five-consumer \textit{in vitro} community using the parameters fitted in Fig.~\ref{fig:community-abundance}(a) (Sec.~\ref{sec:demo-params}), with the observed pairwise exclusion hierarchy imposed; all five consumers persist and approach abundances matching the measured relative composition. (b) Simulated abundance trajectories for the 26-taxon terrestrial community of Fig.~\ref{fig:community-abundance}(c) (Sec.~\ref{sec:demo-params}); all 26 taxa persist and the simulated rank-abundance distribution matches the observation.}
\label{fig:si-c26-cr-ode}
\end{figure}

\noindent\textbf{Fig.~3(a).}
For the two \textit{in vitro} 3- and 5-consumer communities, we use the reported maximum growth rates $\mu^{\max}=(0.66,\,0.45,\,0.77)$ and $(0.54,\,0.89,\,0.72,\,0.36,\,0.25)$ and the measured pairwise exclusion hierarchy, with $\sum_\alpha K_\alpha=6.7\times10^{4}$, $D=0.10$, $K^{M}=240$, $K^{E}=2.1$, $\xi_T=0.040$, $\xi_E=0.088$, and $V^{\max}=0.44$. Subject to this exclusion hierarchy, $m_i$, $w_{i\alpha}$, and $K^T_{ki}$ were fitted within the ranges of Table~\ref{tab:param-ranges}. Full trajectories for the three- and five-consumer simulations are shown in Fig.~\ref{fig:si-emergent-coexistence}(a) and Fig.~\ref{fig:si-c26-cr-ode}(a), respectively.

\noindent\textbf{Figs.~3(b-c).}
For Fig.~3(b), the 49-taxon marine bacterial community uses $S_R=49$, $D=0.10$, $K^M=60$, $w=1.2\times10^{-2}$, $K^E=2.1$, $\xi_T=2.5$, $\xi_E=0.029$, and $V^{\max}=1.0\times10^{5}$ ($\gamma=3.0\times10^{4}$), with the pairwise exclusion hierarchy.
For Fig.~3(c), the 26-taxon terrestrial bacterial community uses $\sum_\alpha K_\alpha=7.1\times10^{5}$, $D=0.14$, and $K^M=240$. The full trajectory for the 26-taxon terrestrial community is shown in Fig.~\ref{fig:si-c26-cr-ode}(b). The parameters used in the 49-taxon marine bacterial community are identical to those in Fig.~3(b). In both community simulations, $K_{\alpha}$, $K^T_{ki}$, $\mu^{\max}_i$, $m_i$, $w$, and $\phi_{i\alpha}$ were adjusted within the reported ranges.

\begin{figure}[htbp]
\centering
\includegraphics[width=\linewidth]{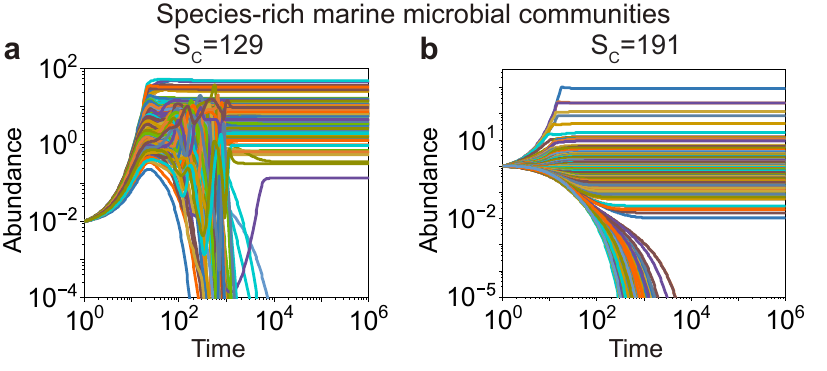}
\caption{Coexistence in species-rich marine communities. Simulated abundance trajectories using the DMFT-fitted parameter sets for the marine communities of Fig.~\ref{fig:community-abundance}(d) with imposed pairwise exclusion (Sec.~\ref{sec:demo-params}); the communities initially comprise (a) 129 and (b) 191 species. Extinctions occur primarily during the transient, after which the surviving species coexist at long times. In (a), 100 of the 129 species persist and 29 are lost; in (b), 118 of the 191 species persist and 73 are lost.}
\label{fig:si-dmft-ode}
\end{figure}

\noindent\textbf{Fig.~3(d).}
For Fig.~3(d), the 129- and 191-taxon marine communities use $S_R=S_C$, $D=0.10$, $K^M=60$, $w=1.2\times10^{-2}$, $K^E=2.1$, $\xi_E=0.029$, and $\sum_\alpha K_\alpha=2.0\times10^{5}$, with imposed pairwise exclusion. 
The 129-taxon fit uses $\xi_T=9.1\times10^{-4}$ and $V^{\max}=3.4\times10^{-3}$; the 191-taxon fit uses $\xi_T=3.6\times10^{-4}$ and $V^{\max}=0.78$. The DMFT fits specify per-species values of $\mu^{\max}_i$, $m_i$, $K^T_{ki}$, and $K_\alpha$ within their reported ranges. ODE trajectories using these DMFT parameter sets are shown in Fig.~\ref{fig:si-dmft-ode}(a) and (b), respectively.

\clearpage
\putbib[SI_reference]
\end{bibunit}
\end{document}